\documentclass[a4paper,12pt]{article}
\usepackage{jheppub} % for details on the use of the package, please see the JINST-author-manual
\usepackage{lineno}
\usepackage{eucal}
\usepackage[export]{adjustbox}
\usepackage[italicdiff]{physics}
\usepackage[utf8]{inputenc}
\usepackage[colorlinks=true, linkcolor=blue, linktocpage=true, citecolor=blue, urlcolor=blue]{hyperref}
\usepackage{relsize}
\usepackage{%geometry, 
physics, bbold, mathrsfs, amssymb, simpler-wick, slashed, float}
\usepackage{cancel}
\usepackage{graphicx}
\usepackage{bm}
\usepackage{amsmath}
\usepackage{mathtools}
\usepackage{amsthm}
\usepackage{amssymb}
\usepackage{eucal}
\usepackage{wasysym}
\usepackage{tipx}
\usepackage{scalerel}
\usepackage{mathalpha}
\usepackage{bbold}
\usepackage{pifont}
\usepackage{slashed}
\usepackage[export]{adjustbox}
\usepackage{textcomp}
\usepackage[nameinlink,noabbrev]{cleveref}
\usepackage{gensymb}
\usepackage{BOONDOX-uprscr}
\usepackage{multirow}
\usepackage{microtype}
\usepackage{booktabs}
\usepackage{enumitem}
\usepackage[normalem]{ulem}
\usepackage{comment}
\usepackage{tikz}
\tikzstyle{block} = [draw,rectangle,thick,minimum height=2em,minimum width=2em]
\tikzstyle{sum} = [draw,circle,inner sep=0mm,minimum size=2mm]
\tikzstyle{connector} = [->,thick]
\tikzstyle{line} = [thick]
\tikzstyle{branch} = [circle,inner sep=0pt,minimum size=1mm,fill=black,draw=black]
\tikzstyle{guide} = []
\tikzstyle{snakeline} = [connector, decorate, decoration={pre length=0.2cm,
                         post length=0.2cm, snake, amplitude=.4mm,
                         segment length=2mm},thick, blue, ->]
\tikzset{graviton/.style={decorate, decoration={snake, amplitude=.3mm, segment length=1.3mm, pre length=0mm, post length=0mm}, double}}
\usepackage[compat=1.1.0]{tikz-feynman}
\usepackage[compat=1.1.0]{tikz-feynhand}
\allowdisplaybreaks
  \newcommand{\sid}[1]{\textcolor{violet}{\textbf{#1}} }

\newcommand{\Order}{\mathcal O}

\newcommand{\bP}{\vec P}
\newcommand{\bq}{\vec q}

\newcommand{\gb}{\bar g}

\newcommand{\chcons}{{\chi_{\rm av}^{\rm real}}}
\newcommand{\chabs}{{\chi_{\rm av}^{\rm abs}}}

\abstract{
We revisit the subject of eikonal exponentiation. We show that the exponentiation achieved using worldline quantum field theory (WQFT) rules has a subtle point. The Fourier transform of the scattering amplitude cannot simply be written as the exponentiation of the eikonal phase computed according to WQFT rules which naturally introduce a dependence on the  averaged momentum of a given  scattering particle. Nonetheless the scattering amplitude in momentum space can be written as an integral over the exponentiated (averaged) eikonal phase.  We point out that there is a different worldline organization built around a new set of worldline contractions which leads to the exponentiation of the Fourier transform of the scattering amplitude.   The new (incoming) eikonal phase depends on the incoming momentum.  The two eikonals represent different organizations of the classical limit.  We compute these two eikonals for different theories: non-relativistic quantum mechanics, scalar Yukawa and QED in the probe limit and in full generality for comparable masses, up to two loops. The eikonals are distinct and have divergent terms. Nonetheless they both yield the same physical scattering picture. We show this by computing observables and deriving the incoming and averaged saddles. We extract the momentum transferred and scattering angle from solving either the incoming or averaged saddle.  They agree and and are finite, as expected. In particular, the two-loop averaged eikonal phase has both a real divergence and an imaginary divergence. The imaginary divergence suppresses the exclusive scattering channel. Following Weinberg we  include outgoing states containing soft radiation. Their contribution cancels the exclusive IR imaginary eikonal pole.

}

\begin{document}

\title{
Eikonals, Saddles and Observables
}
\date{\today}
\author[b, a]{Yuchen Du,}
\author[a]{Siddarth Ajith,}
\author[a]{Ravisankar Rajagopal,}
\author[a]{and Diana Vaman}
\affiliation[a]{Department of Physics,  University of Virginia, \\ Charlottesville, Virginia 22904-4714, USA}
\affiliation[b]{School of Physics and Shing-Tung Yau Center, Southeast University, \\
Nanjing 210018, China}

\emailAdd{yd3gh@seu.edu.cn, sa4fb@virginia.edu, rr2yj@virginia.edu, dv3h@virginia.edu}

\maketitle
\section{Introduction}

 The classical limit of scattering amplitudes has become increasingly a rich topic of research in the context of quantum field theory. This has led to new and deeper understanding of the underlying classical physics from novel perspectives. Multiple formalisms and prescriptions have enjoyed renewed interest in these studies, including the observable-forward method of KMOC \cite{Kosower:2018adc, Maybee:2019jus, Cristofoli:2021vyo,Cristofoli:2021jas}, the eikonal approach to scattering in quantum field theory (QFT) \cite{Levy:1969cr, DiVecchia:2023frv, DiVecchia:2021bdo, Bjerrum-Bohr:2021vuf, DiVecchia:2022piu}, and worldline methods  \cite{Mogull:2020sak, Jakobsen:2021smu, Jakobsen:2021lvp, Jakobsen:2021zvh, porto-conservative-dynamics-fourth,porto-bootstraping,porto-conservative-dynamics-third,porto-eft-radiation-reaction,porto-main,Kalin:2020fhe,Porto:2005ac,Porto:2016pyg}.
 
 In particular, a common formulation of the eikonal method uses a transverse Fourier transform at fixed center-of-mass energy to express the elastic $S$-matrix in terms of an exponentiated eikonal phase.
 WQFT offers a shortcut to the classical limit of the amplitude, since
 each worldline contraction carries a factor of $\hbar$, making it
 straightforward to identify classical terms at each order in
 perturbation theory.
 Close connections among these formalisms have been
established~\cite{Damgaard:2023vnx, Ajith:2024fna}.
Here we compare two ways of organizing the worldline calculation,
one at fixed average momenta and the other at fixed incoming momenta.
We examine how these choices affect eikonal exponentiation and how
the two descriptions can be reconciled at the level of observables. 

In this paper, we revisit worldline eikonal exponentiation~\cite{Du:2024rkf}. Using conventional WQFT rules, the scattering amplitude can be written as the Fourier transform of an auxiliary kernel at fixed averaged momentum $P^\mu=(p^\mu+p'^\mu)/2$. This kernel is obtained by resumming the perturbative expansion in the eikonal limit. We show, however, that this does not constitute an exponentiation of the complete physical amplitude at fixed incoming momentum: once the incoming on-shell condition is restored, $P^\mu$ and the momentum transfer $q^\mu=p'^\mu-p^\mu$ are correlated.

We then construct an alternative incoming-momentum WQFT organization by modifying the worldline $\expval{xx}$ correlations such that the physical scattering amplitude itself factorizes and exponentiates. The resulting incoming eikonal phase $\chi_{\rm in}(p,b)$ can be computed explicitly, and its Fourier variable $b^\mu$ is genuinely conjugate to the physical momentum transfer $q^\mu$. 

When taking the classical limit of quantum field theory, the path integral is dominated by a saddle point, which determines the classical trajectory in WQFT (this is essentially the WKB approximation truncated at classical order in our work). This precisely gives the eikonal. The incoming and averaged eikonal phases yield different corresponding saddle points, but we show that they yield the same physical scattering observables.

We perform an observable analysis using both eikonals. For concreteness, we compute the expectation value of the outgoing momentum, and we work at first in the probe limit. We construct an incoming wave packet localized at $\vec p_0$, and write the saddle point equations.  Although the eikonal phases $\chi_{\rm av}$ and $\chi_{\rm in}$ are different, the two eikonals yield the same physical scattering map after solving their corresponding saddles. Neither  saddle coordinate $b_*$ is to be equated with any of the impact parameters, $\vec b_J$ (which is transverse to the incoming momentum $\vec p_0$), or $\vec b_E$ (which is transverse to the average momentum $\vec P_0=(\vec p_0+\vec p')/2$). Interestingly, the incoming eikonal phase is finite to one and two-loops, while the averaged eikonal phase is divergent at two-loop. This gives an complementary approach to the Magnusian that yields a divergence-free real part of the eikonal~\cite{Kim:2024svw,Kim:2025gis,Kim:2025olv,Guo:2026xaw}. However, the physical scattering angle and momentum transferred are finite and agree in both saddle solutions. We demonstrate this in two theories, scalar Yukawa and scalar QED, working in perturbation theory up to two loops. We then move away from the probe limit. We construct the incoming and averaged saddles in the case of a 2-into-2 relativistic scattering, in the center of mass (COM) frame. Lastly, we solve the saddles in both theories and demonstrate that they yield consistent results. These results show that the classical scattering information is encoded jointly in the eikonal and the corresponding saddle equations. Different parameterizations of the eikonal through a change of the worldline propagator re-shuffle the classical data between the eikonal and the saddle equations.

The structure of the paper is as follows.
In Sect.~\ref{sect:eikonals}, we discuss the two eikonals. 
In Sect.~\ref{sect:saddles} we outline the connection between either eikonal and their relation to the saddle equations. In Sect.~\ref{sect:observables} we outline how observables are calculated to show consistency in either case for physically meaningful quantities. We also demonstrate the calculation in scalar Yukawa and scalar QED in the probe limit here. In Sect.~\ref{sect:beyond-probe}, we go beyond the probe limit to solve the comparable mass case. Finally, in Sect.~\ref{sect:conclusions}, we summarize results, give our conclusion, and detail some future work. In Appendix~\ref{sect:conventions}, present our  conventions.

{\bf Note added in preparation:} While this manuscript was being written, we became aware of Ref.~\cite{Bautista:2026ozj} which has partial overlap with this work. 

\section{Eikonals: Incoming and Averaged}\label{sect:eikonals}

We consider the two-into-two scattering amplitude of spin-0 particles. These particles interact through long range forces; the force carrier quanta are either massless scalars,  photons, or gravitons. We work in the eikonal regime, where the momenta of the particles which are scattering are much larger than those of the force carriers.

Physically, this regime corresponds to an effective interaction potential between the scattering particles which changes slowly with distance.  The scattering particles are treated with a first quantized formalism  and are described using quantized worldines. The $\hat x_{1,2} (\tau)$ are coordinates of the quantized worldlines and overdots denote $\tau$-derivatives. The expectation value is computed using Wick's theorem and the (infinite) worldline Green's function, which we  refer to as an $\langle x x\rangle$ contraction on the worldline, is given by
\begin{equation}
    \left\langle\mathcal{T} \hat x^\mu\left(\tau_i\right) \hat x^\nu\left(\tau_j\right)\right\rangle=-\frac{i}{2} \eta^{\mu \nu}\left|\tau_i-\tau_j\right|.
\label{corav}
\end{equation}

We take the classical limit of the scattering amplitude and interpret it  as an $\hbar$ expansion. 
Specifically we take
\begin{equation}
    p_{1,2}^\mu=\hbar \bar p_{1,2} = \text{finite}, \qquad \bar k_i^\mu = \frac{k_i^\mu}\hbar=\text{finite,}
\end{equation}
with $p_{1,2}$ denoting the incoming momenta of the scattering particles and $k_i$ the momenta of the exchanged quanta.
%We keep $p_{1,2}$ and $\bar k_i$ finite as $\hbar\to 0$.

We also rescale the worldline time $\tau \to \tau/\hbar$. This naturally introduces an $\hbar$ in the $\langle xx\rangle$ contractions:
\begin{equation}
     \left\langle\mathcal{T} \hat x^\mu\left(\tau_i\right) \hat x^\nu\left(\tau_j\right)\right\rangle=-\frac{i}{2} \eta^{\mu \nu}\hbar \left|\tau_i-\tau_j\right|.
\end{equation}
After performing the contractions with the in- and out- vertex operators which create the on-shell scattering states,  the final form of a single the worldline interacting with $N$ background quanta is
\begin{equation}\label{eq-wl-with-inout-contractions-done-cls}
   {\mathcal{M}}_N\left(p, p^{\prime}\right) = 2 \hbar^{N-1}\left(\prod_{j=1}^{N-1} \int_{-\infty}^{\infty} d \tau_j e^{-\epsilon\left|\tau_j\right|}\right)\left\langle\mathcal{T}\left(\hat{V}_1\left(\bar{k}_1, \tau_1\right) \hat{V}_2\left(\bar{k}_2, \tau_2\right) \cdots \hat{V}_N\left(\bar{k}_N, 0\right)\right)\right\rangle
\end{equation}
with
\begin{equation}
    \hat{V}(\bar k, \tau)=\left(\begin{array}{c}
                -i \bar{g} \\
                -\frac{i}\hbar \bar{Q} \varepsilon_\mu (P^\mu+\dot{\hat{x}}^\mu(\tau)) \\
                -\frac{i}{2\hbar} \bar{\kappa} \varepsilon_{\mu \nu}\left(P^\mu+\dot{\hat{x}}^\mu(\tau)\right)\left(P^\nu+\dot{\hat{x}}^\nu(\tau)\right)
            \end{array}\right) e^{i \bar{k} \cdot(P \tau+\hat{x}(\tau))}, \qquad   \bar P \equiv \frac{\bar{p} + \bar p'}{2}.
\end{equation}
where the entries represent a scalar, 
photon and graviton emission vertex respectively, {with $\bar g$\footnote{the three-point vertex of the corresponding field theory has coefficient $-2i\bar{g}$.}, $\bar Q$, and $\bar \kappa = \sqrt{8 \pi  \hbar G}$ the corresponding couplings.}    The ``polarizations" $\varepsilon_\mu$ and $\varepsilon_{\mu\nu}$ are placeholders for the photon and graviton vertex index structure.   The incoming and outgoing momenta are on-shell.
The outgoing momentum on-shell condition $\delta (p'{}^2+m_1^2)=\delta(p'{}^2-p^2)=\delta (2 P\cdot q)$ can be traded off for another integration over the worldtime $\tau_N$ due to the translation invariance of the $\expval{xx}$ worldline correlator \eqref{corav}:
\begin{equation}
   {\mathcal{M}}_N\left(p, p^{\prime}\right)\delta(2 \bar P\cdot \hbar \bar q)=\hbar^{N}\left(\prod_{j=1}^{N} \int_{-\infty}^{\infty} d \tau_j e^{-\epsilon\left|\tau_j\right|}\right)\left\langle\mathcal{T}\left(\hat{V}_1\left(\bar{k}_1, \tau_1\right) %\hat{V}_2\left(\bar{k}_2, \tau_2\right)
 \cdots \hat{V}_N\left(\bar{k}_N, \tau_N\right)\right)\right\rangle%\equiv \tilde {\mathcal M}_N\left(p, p^{\prime}\right)
\label{tilm1}
\end{equation}
We keep the incoming on-shell delta-function as a separate factor, and we will treat it as part of the integration measure over the incoming state wave packet.

There is a separate energy-momentum conservation Dirac delta which is implicit in \eqref{tilm1}, which we will make explicit and impose by introducing an additional integration variable, $b^\mu$. Note that despite its name, $b$  is a dummy variable and should not be interpreted as impact parameter. We write,
\begin{align}
    \tilde {\mathcal M}_N\left(p, p^{\prime}\right) &\equiv \mathcal M_N(p,p')\delta(2 P\cdot q) \delta^d(p'-p-\sum k)\\
    &=\hbar^{N}\int_b e^{i (-p'+p)\cdot b}\left(\prod_{j=1}^{N} \int_{-\infty}^{\infty} d \tau_j e^{-\epsilon\left|\tau_j\right|}\right)\expval{\mathcal{T}\left(\tilde{V}_1\left(\bar{k}_1, \tau_1\right) \cdots \tilde{V}_N\left(\bar{k}_N, \tau_N\right) \right) }
\end{align}
where $b$ now gets incorporated into the vertex operators:
\begin{equation}
    \hat{V}(\bar k, \tau)=\left(\begin{array}{c}
                -i \bar{g} \\
                -\frac{i}\hbar \bar{Q} \varepsilon_\mu (P^\mu+\dot{\hat{x}}^\mu(\tau)) \\
                -\frac{i}{2\hbar} \bar{\kappa} \varepsilon_{\mu \nu}\left(P^\mu+\dot{\hat{x}}^\mu(\tau)\right)\left(P^\nu+\dot{\hat{x}}^\nu(\tau)\right)
            \end{array}\right) e^{i \bar{k} \cdot(b+P \tau+\hat{x}(\tau))}, \qquad   \bar P \equiv \frac{\bar{p} + \bar p'}{2}.\label{avvertex}
\end{equation}

To construct the two-into-two scattering amplitude all that is left to do is to join the two worldline amplitudes by gluing them with connected trees of the mediator particles: 
\begin{align}
    i\mathcal A_L (p_1,p'_1,p_2,p'_2) = \sum \# \int_b\int_{\bar k_1, \cdots, \bar k_{N_1+N_2}}^{} e^{-i \bar{q}\cdot b} \,\tilde{\mathcal{M}}_{N_1}(p_1, p_1') \cdot \qty(T^{(1)}  T^{(2)} ...) \cdot \tilde{\mathcal{M}}_{N_2}(p_2, p_2')\,,\label{eq-amplitude-formula_general}
\end{align}
where we note that the overall energy momentum conservation reduced the two $b$ integrals (one for each worldline) to a single integral. The only implicit condition in \eqref{eq-amplitude-formula_general} is the on-shell condition on the incoming particles. However, as mentioned before, this can be included in  the Lorentz-invariant  integration measure over the incoming particles' wave packets.

In \eqref{eq-amplitude-formula_general},  all tensor indices were suppressed, $T^{(i)}$ are  connected $n$-point diagrams of the mediators, and $\#$ is the symmetry factors due to indistinguishable diagrams, and we are summing over all possible $T^{(i)}$ diagrams.  Lastly, 
$q$ denotes momentum transfer
\begin{equation}
q^\mu=(p'_1-p_1)^\mu=\hbar \bar q^\mu.
\end{equation}

The $\hbar$ expansion is mapped into
into an expansion in the number of contractions between the vertex operators: e.g. one connected tree joining the two worldlines is a classical (order $1/\hbar$) contribution,  two connected trees joining the two worldlines, with no $\langle xx\rangle$ contraction of the vertices is of order $1/\hbar^2$ and therefore superclassical,  while two mediator connected trees joining the two worldlines linked with a worldline $\langle xx\rangle$ contraction are classical (order $1/\hbar$).  
We call diagrams reducible if there are connected mediator trees $\prod_j T^{(j)}$ which are not linked to others by worldline contractions. Otherwise, the diagrams with all mediator trees linked minimally with worldline contractions are called irreducible~\cite{Ajith:2024fna}. 

We denote the classical and irreducible terms for each loop order \(L\) by \(i\chi_L\) and quantum irreducible terms for each \(L\) will be denoted by \(i\Delta_L^{(j)}\), where \(j\) denotes the order in \(\hbar\). For example,  in scalar QED the leading order irreducible terms are
\begin{equation}
    i\chi_0 = \begin{tikzpicture}[baseline=0cm,scale=0.4]
      \begin{feynhand}
          %top and bottom start and end vertices
          \vertex (top1) at (-4, 1);
          \vertex (topN) at (+3.5, 1);
          \vertex (bot1) at (-4.5, -1);
          \vertex (botN) at (+4.5, -1);
          %intermediate vertices with dots present for top line
      %    \vertex [dot](tl3) at (-3,1){};
      %    \vertex [dot](tl2) at (-2,1){};
      %    \vertex [dot](tl1) at (-1,1){};
         \vertex [dot](tm) at (0,1){};
      %    \vertex [dot](tr1) at (1,1){};
      %    \vertex [dot](tr2) at (2,1){};
      %    \vertex [dot](tr3) at (3,1){};
          %intermediate vertices with dots absent for top line
      %    \vertex [dot](tl3) at (-3,1);
      %    \vertex [dot](tl2) at (-2,1);
         \vertex [dot](tl1) at (-1,1);
         % \vertex [dot](tm) at (0,1);
         \vertex [dot](tr1) at (1,1);
      %    \vertex [dot](tr2) at (2,1);
      %    \vertex [dot](tr3) at (3,1);

           %for cdots
          \vertex (mm) at (0,0.4);
           \vertex (mr1) at (1,0.4);

          %intermediate vertices with dots present for bottom line
          % \vertex [dot](bl3) at (-3,-1){};
          % \vertex [dot](bl2) at (-2,-1){};
          % \vertex [dot](bl1) at (-1,-1){};
          \vertex [dot](bm) at (0,-1){};
          % \vertex [dot](br1) at (1,-1){};
          % \vertex [dot](br2) at (2,-1){};
          % \vertex [dot](br3) at (3,-1){};
         %intermediate vertices with dots absent for top line
          \vertex [dot](bl3) at (-3,-1);
          \vertex [dot](bl2) at (-2,-1);
          \vertex [dot](bl1) at (-1,-1);
          % \vertex [dot](bm) at (0,-1);
          \vertex [dot](br1) at (1,-1);
          \vertex [dot](br2) at (2,-1);
          \vertex [dot](br3) at (3,-1);

         %%%%%%% propagator zone %%%%%%%
         \propag [ghost] (bl1) to (br1); 
         \propag [ghost] (tl1) to (tr1); 
         \propag[photon, red] (bm) to (tm);
      %    \propag[photon, red] (tl2) to (bl2);
      %    \propag[photon, red] (tm) to (bm);
      %    \propag[photon, red] (tr1) to (br1);
      %    \propag[photon, red] (tr2) to (br2);

      %    \propag[plain, ultra thick, black] (tl3) to (tl2);
      %    \propag[plain, ultra thick, black] (tm) to (tr1);
      %    \propag[plain, ultra thick, black] (tr1) to [in=135, out=45, looseness=1](tr2);
      %    \propag[plain, ultra thick, black] (tr1) to (tr2);
      \end{feynhand}
   \end{tikzpicture}, \quad i\chi_1 =\begin{tikzpicture}[baseline=0cm,scale=0.4]
      \begin{feynhand}
          %top and bottom start and end vertices
          \vertex (top1) at (-4, 1);
          \vertex (topN) at (+3.5, 1);
          \vertex (bot1) at (-4.5, -1);
          \vertex (botN) at (+4.5, -1);
          %intermediate vertices with dots present for top line
      %    \vertex [dot](tl3) at (-3,1){};
      %    \vertex [dot](tl2) at (-2,1){};
         \vertex [dot](tl1) at (-1,1){};
         \vertex [dot](tm) at (0,1){};
      %    \vertex [dot](tr1) at (1,1){};
      %    \vertex [dot](tr2) at (2,1){};
      %    \vertex [dot](tr3) at (3,1){};
          %intermediate vertices with dots absent for top line
      %    \vertex [dot](tl3) at (-3,1);
         \vertex [dot](tl2) at (-2,1);
      %    \vertex [dot](tl1) at (-1,1);
      %    \vertex [dot](tm) at (0,1);
         \vertex [dot](tr1) at (1,1);
      %    \vertex [dot](tr2) at (2,1);
      %    \vertex [dot](tr3) at (3,1);

           %for cdots
          \vertex (mm) at (0,0.4);
           \vertex (mr1) at (1,0.4);

          %intermediate vertices with dots present for bottom line
          % \vertex [dot](bl3) at (-3,-1){};
         %  \vertex [dot](bl2) at (-2,-1){};
          \vertex [dot](bl1) at (-1,-1){};
          \vertex [dot](bm) at (0,-1){};
         %  \vertex [dot](br1) at (1,-1){};
          % \vertex [dot](br2) at (2,-1){};
          % \vertex [dot](br3) at (3,-1){};
         %intermediate vertices with dots absent for top line
         %  \vertex [dot](bl3) at (-3,-1);
          \vertex [dot](bl2) at (-2,-1);
         %  \vertex [dot](bl1) at (-1,-1);
         %  \vertex [dot](bm) at (0,-1);
          \vertex [dot](br1) at (1,-1);
         %  \vertex [dot](br2) at (2,-1);
         %  \vertex [dot](br3) at (3,-1);

         %%%%%%% propagator zone %%%%%%%
         \propag [ghost] (tl2) to (tr1); 
         \propag [ghost] (bl2) to (br1); 
         \propag[photon, red] (tl1) to (bl1);
         \propag[photon, red] (tm) to (bm);
      %    \propag[photon, red] (tm) to (bm);
      %    \propag[photon, red] (tr1) to (br1);
      %    \propag[photon, red] (tr2) to (br2);

         \propag[plain, ultra thick, black] (tl1) to (tm);
      %    \propag[plain, ultra thick, black] (tm) to (tr1);
      %    \propag[plain, ultra thick, black] (tr1) to [in=135, out=45, looseness=1](tr2);
      %    \propag[plain, ultra thick, black] (tr1) to (tr2);
      \end{feynhand}
   \end{tikzpicture}  + \begin{tikzpicture}[baseline=0cm,scale=0.4]
      \begin{feynhand}
          %top and bottom start and end vertices
          \vertex (top1) at (-4, 1);
          \vertex (topN) at (+3.5, 1);
          \vertex (bot1) at (-4.5, -1);
          \vertex (botN) at (+4.5, -1);
          %intermediate vertices with dots present for top line
      %    \vertex [dot](tl3) at (-3,1){};
      %    \vertex [dot](tl2) at (-2,1){};
         \vertex [dot](tl1) at (-1,1){};
         \vertex [dot](tm) at (0,1){};
      %    \vertex [dot](tr1) at (1,1){};
      %    \vertex [dot](tr2) at (2,1){};
      %    \vertex [dot](tr3) at (3,1){};
          %intermediate vertices with dots absent for top line
      %    \vertex [dot](tl3) at (-3,1);
         \vertex [dot](tl2) at (-2,1);
      %    \vertex [dot](tl1) at (-1,1);
      %    \vertex [dot](tm) at (0,1);
         \vertex [dot](tr1) at (1,1);
      %    \vertex [dot](tr2) at (2,1);
      %    \vertex [dot](tr3) at (3,1);

           %for cdots
          \vertex (mm) at (0,0.4);
           \vertex (mr1) at (1,0.4);

          %intermediate vertices with dots present for bottom line
          % \vertex [dot](bl3) at (-3,-1){};
         %  \vertex [dot](bl2) at (-2,-1){};
          \vertex [dot](bl1) at (-1,-1){};
          \vertex [dot](bm) at (0,-1){};
         %  \vertex [dot](br1) at (1,-1){};
          % \vertex [dot](br2) at (2,-1){};
          % \vertex [dot](br3) at (3,-1){};
         %intermediate vertices with dots absent for top line
         %  \vertex [dot](bl3) at (-3,-1);
          \vertex [dot](bl2) at (-2,-1);
         %  \vertex [dot](bl1) at (-1,-1);
         %  \vertex [dot](bm) at (0,-1);
          \vertex [dot](br1) at (1,-1);
         %  \vertex [dot](br2) at (2,-1);
         %  \vertex [dot](br3) at (3,-1);

         %%%%%%% propagator zone %%%%%%%
         \propag [ghost] (tl2) to (tr1); 
         \propag [ghost] (bl2) to (br1); 
         \propag[photon, red] (tl1) to (bl1);
         \propag[photon, red] (tm) to (bm);
      %    \propag[photon, red] (tm) to (bm);
      %    \propag[photon, red] (tr1) to (br1);
      %    \propag[photon, red] (tr2) to (br2);

         \propag[plain, ultra thick, black] (bl1) to (bm);
      %    \propag[plain, ultra thick, black] (tm) to (tr1);
      %    \propag[plain, ultra thick, black] (tr1) to [in=135, out=45, looseness=1](tr2);
      %    \propag[plain, ultra thick, black] (tr1) to (tr2);
      \end{feynhand}
   \end{tikzpicture} ,
\end{equation} 
% and,
\begin{equation}
    i\Delta_1^{(1)} = \begin{tikzpicture}[baseline=0cm,scale=0.4]
      \begin{feynhand}
          %top and bottom start and end vertices
          \vertex (top1) at (-4, 1);
          \vertex (topN) at (+3.5, 1);
          \vertex (bot1) at (-4.5, -1);
          \vertex (botN) at (+4.5, -1);
          %intermediate vertices with dots present for top line
      %    \vertex [dot](tl3) at (-3,1){};
      %    \vertex [dot](tl2) at (-2,1){};
         \vertex [dot](tl1) at (-1,1){};
         \vertex [dot](tm) at (0,1){};
      %    \vertex [dot](tr1) at (1,1){};
      %    \vertex [dot](tr2) at (2,1){};
      %    \vertex [dot](tr3) at (3,1){};
          %intermediate vertices with dots absent for top line
      %    \vertex [dot](tl3) at (-3,1);
         \vertex [dot](tl2) at (-2,1);
      %    \vertex [dot](tl1) at (-1,1);
      %    \vertex [dot](tm) at (0,1);
         \vertex [dot](tr1) at (1,1);
      %    \vertex [dot](tr2) at (2,1);
      %    \vertex [dot](tr3) at (3,1);

           %for cdots
          \vertex (mm) at (0,0.4);
           \vertex (mr1) at (1,0.4);

          %intermediate vertices with dots present for bottom line
          % \vertex [dot](bl3) at (-3,-1){};
         %  \vertex [dot](bl2) at (-2,-1){};
          \vertex [dot](bl1) at (-1,-1){};
          \vertex [dot](bm) at (0,-1){};
         %  \vertex [dot](br1) at (1,-1){};
          % \vertex [dot](br2) at (2,-1){};
          % \vertex [dot](br3) at (3,-1){};
         %intermediate vertices with dots absent for top line
         %  \vertex [dot](bl3) at (-3,-1);
          \vertex [dot](bl2) at (-2,-1);
         %  \vertex [dot](bl1) at (-1,-1);
         %  \vertex [dot](bm) at (0,-1);
          \vertex [dot](br1) at (1,-1);
         %  \vertex [dot](br2) at (2,-1);
         %  \vertex [dot](br3) at (3,-1);

         %%%%%%% propagator zone %%%%%%%
         \propag [ghost] (tl2) to (tr1); 
         \propag [ghost] (bl2) to (br1); 
         \propag[photon, red] (tl1) to (bl1);
         \propag[photon, red] (tm) to (bm);
      %    \propag[photon, red] (tm) to (bm);
      %    \propag[photon, red] (tr1) to (br1);
      %    \propag[photon, red] (tr2) to (br2);

         \propag[plain, ultra thick, black] (tl1) to (tm);
         \propag[plain, ultra thick, black] (tl1) to [out=90, in=90](tm);
      %    \propag[plain, ultra thick, black] (tm) to (tr1);
      %    \propag[plain, ultra thick, black] (tr1) to [in=135, out=45, looseness=1](tr2);
      %    \propag[plain, ultra thick, black] (tr1) to (tr2);
      \end{feynhand}
   \end{tikzpicture}  + \begin{tikzpicture}[baseline=0cm,scale=0.4]
      \begin{feynhand}
          %top and bottom start and end vertices
          \vertex (top1) at (-4, 1);
          \vertex (topN) at (+3.5, 1);
          \vertex (bot1) at (-4.5, -1);
          \vertex (botN) at (+4.5, -1);
          %intermediate vertices with dots present for top line
      %    \vertex [dot](tl3) at (-3,1){};
      %    \vertex [dot](tl2) at (-2,1){};
         \vertex [dot](tl1) at (-1,1){};
         \vertex [dot](tm) at (0,1){};
      %    \vertex [dot](tr1) at (1,1){};
      %    \vertex [dot](tr2) at (2,1){};
      %    \vertex [dot](tr3) at (3,1){};
          %intermediate vertices with dots absent for top line
      %    \vertex [dot](tl3) at (-3,1);
         \vertex [dot](tl2) at (-2,1);
      %    \vertex [dot](tl1) at (-1,1);
      %    \vertex [dot](tm) at (0,1);
         \vertex [dot](tr1) at (1,1);
      %    \vertex [dot](tr2) at (2,1);
      %    \vertex [dot](tr3) at (3,1);

           %for cdots
          \vertex (mm) at (0,0.4);
           \vertex (mr1) at (1,0.4);

          %intermediate vertices with dots present for bottom line
          % \vertex [dot](bl3) at (-3,-1){};
         %  \vertex [dot](bl2) at (-2,-1){};
          \vertex [dot](bl1) at (-1,-1){};
          \vertex [dot](bm) at (0,-1){};
         %  \vertex [dot](br1) at (1,-1){};
          % \vertex [dot](br2) at (2,-1){};
          % \vertex [dot](br3) at (3,-1){};
         %intermediate vertices with dots absent for top line
         %  \vertex [dot](bl3) at (-3,-1);
          \vertex [dot](bl2) at (-2,-1);
         %  \vertex [dot](bl1) at (-1,-1);
         %  \vertex [dot](bm) at (0,-1);
          \vertex [dot](br1) at (1,-1);
         %  \vertex [dot](br2) at (2,-1);
         %  \vertex [dot](br3) at (3,-1);

         %%%%%%% propagator zone %%%%%%%
         \propag [ghost] (tl2) to (tr1); 
         \propag [ghost] (bl2) to (br1); 
         \propag[photon, red] (tl1) to (bl1);
         \propag[photon, red] (tm) to (bm);
      %    \propag[photon, red] (tm) to (bm);
      %    \propag[photon, red] (tr1) to (br1);
      %    \propag[photon, red] (tr2) to (br2);

         \propag[plain, ultra thick, black] (tl1) to (tm);
         \propag[plain, ultra thick, black] (bl1) to (bm);
        
      %    \propag[plain, ultra thick, black] (tm) to (tr1);
      %    \propag[plain, ultra thick, black] (tr1) to [in=135, out=45, looseness=1](tr2);
      %    \propag[plain, ultra thick, black] (tr1) to (tr2);
      \end{feynhand}
   \end{tikzpicture} +
   \begin{tikzpicture}[baseline=0cm,scale=0.4]
      \begin{feynhand}
          %top and bottom start and end vertices
          \vertex (top1) at (-4, 1);
          \vertex (topN) at (+3.5, 1);
          \vertex (bot1) at (-4.5, -1);
          \vertex (botN) at (+4.5, -1);
          %intermediate vertices with dots present for top line
      %    \vertex [dot](tl3) at (-3,1){};
      %    \vertex [dot](tl2) at (-2,1){};
         \vertex [dot](tl1) at (-1,1){};
         \vertex [dot](tm) at (0,1){};
      %    \vertex [dot](tr1) at (1,1){};
      %    \vertex [dot](tr2) at (2,1){};
      %    \vertex [dot](tr3) at (3,1){};
          %intermediate vertices with dots absent for top line
      %    \vertex [dot](tl3) at (-3,1);
         \vertex [dot](tl2) at (-2,1);
      %    \vertex [dot](tl1) at (-1,1);
      %    \vertex [dot](tm) at (0,1);
         \vertex [dot](tr1) at (1,1);
      %    \vertex [dot](tr2) at (2,1);
      %    \vertex [dot](tr3) at (3,1);

           %for cdots
          \vertex (mm) at (0,0.4);
           \vertex (mr1) at (1,0.4);

          %intermediate vertices with dots present for bottom line
          % \vertex [dot](bl3) at (-3,-1){};
         %  \vertex [dot](bl2) at (-2,-1){};
          \vertex [dot](bl1) at (-1,-1){};
          \vertex [dot](bm) at (0,-1){};
         %  \vertex [dot](br1) at (1,-1){};
          % \vertex [dot](br2) at (2,-1){};
          % \vertex [dot](br3) at (3,-1){};
         %intermediate vertices with dots absent for top line
         %  \vertex [dot](bl3) at (-3,-1);
          \vertex [dot](bl2) at (-2,-1);
         %  \vertex [dot](bl1) at (-1,-1);
         %  \vertex [dot](bm) at (0,-1);
          \vertex [dot](br1) at (1,-1);
         %  \vertex [dot](br2) at (2,-1);
         %  \vertex [dot](br3) at (3,-1);

         %%%%%%% propagator zone %%%%%%%
         \propag [ghost] (tl2) to (tr1); 
         \propag [ghost] (bl2) to (br1); 
         \propag[photon, red] (tl1) to (bl1);
         \propag[photon, red] (tm) to (bm);
      %    \propag[photon, red] (tm) to (bm);
      %    \propag[photon, red] (tr1) to (br1);
      %    \propag[photon, red] (tr2) to (br2);

         \propag[plain, ultra thick, black] (bl1) to (bm);
         \propag[plain, ultra thick, black] (bl1) to [out=-90, in=-90](bm);
      %    \propag[plain, ultra thick, black] (tm) to (tr1);
      %    \propag[plain, ultra thick, black] (tr1) to [in=135, out=45, looseness=1](tr2);
      %    \propag[plain, ultra thick, black] (tr1) to (tr2);
      \end{feynhand}
   \end{tikzpicture} ,
\end{equation}
and so on. 
If a general term in the worldline $\hbar$ expansion  factorizes into \(a_n\) copies of \(\chi_n\), and $b_m$ copies of $\Delta_m$, then it can be written as
\begin{equation}\label{eq-term-split-qed}
    \prod_{n} \frac{(i\chi_n)^{a_n}}{a_n!}\prod_m \frac{(i\Delta_m)^{b_m}}{b_m!}.
\end{equation}
Summing over all possible values of \(\qty{a_1, a_2, \cdots}\) and similarly for the quantum $b_1, b_2, \cdots$ multiplicities, such that at least one of the \(a_n\) or $b_m$'s are non-zero, gives the full amplitude in the eikonal limit.

The exponentiation of the eikonal is the statement that
the Fourier-transform of the scattering amplitude can be written as \begin{equation}
    i\tilde{\mathcal A}(b) = e^{i(\chi+\Delta)} - 1\,,
 \label{expeik}
 \end{equation}
 where $\chi =\chi_0+\chi_1+\dots$ is the classical contribution to the eikonal phase and $\chi_n$ are the classical eikonal contributions at a given loop order. $\Delta$ are the quantum corrections, suppressed by factors of $\hbar$ at each loop order  and they will be largely ignored in this paper. The variable $b$ is the Fourier-conjugate to the momentum transfer $q$.

In \cite{Du:2024rkf}, the proof of the exponentiation relied on two observations: the factorization of the worldline amplitude $\tilde{\mathcal{M}}_{N_1}(p_1, p_1')$ and establishing the combinatorics necessary for exponentiation.

There is however a subtle aspect which is the subject of this paper. Namely, while  the worldline amplitude $ \mathcal M(b)$ given by
\begin{equation}
\mathcal M(b;p,p')=\int dk_1 \dots dk_N  e^{i b\cdot (k_1+\dots k_N)}\int d\tau_1\dots\int d\tau_N \langle V_1(P, k_1; \tau_1)\dots V_N(P,k_2;  \tau_N)\rangle\label{wlfact}
\end{equation}
factorizes, which is to say that if there are no worldline contractions between two subsets $V_{i=1,\dots I}$ and $V_{i=I+1,\dots N}$ then $\langle V_1(P, k_1; \tau_1)\dots V_N(P,k_2 \tau_N)\rangle=\langle V_1\dots V_I\rangle \langle V_{I+1}\dots V_N\rangle$,  this na\"ive factorization does not hold for the  Fourier-transform scattering  amplitude $ \tilde {\mathcal A}(b)$. The reason is the on-shell condition for the incoming momentum, a condition which is implied, though not explicit in \eqref{wlfact}. While all the vertex operators depend on the averaged in-out momentum $P=(p_1+p'_1)/2$, the on-shell condition depends on the incoming momentum: $\delta(p_1^2+m^2)$. If we were to translate it into a $P$-dependent distribution  using $\delta((P-q/2)^2+m_1^2)=\delta(P^2+\hbar ^2 \bar q^2/4+m_1^2)$ ,  it would spoil the factorization of the worldline amplitude $\tilde{\mathcal  {A}}(b)$. 

Nonetheless, one must distinguish between exponentiation as a resummation of the perturbative series in the classical limit and the more specific claim that the amplitude \(i\tilde{\mathcal A}(b)\) itself exponentiates according to the “averaged” WQFT rules. It is the latter, rather than the former, that fails. The exponentiation of the eikonal should instead be interpreted as a statement that the momentum space amplitude is written as the $b$-integral of the ``averaged" WQFT eikonal,
\begin{align}
    i\mathcal A(p_1,p'_1,p_2,p'_2) =\int_{b } e^{-i \bar q\cdot b} \qty(e^{i\chi_{\rm {av}}(P_1,P_2,b)}(1+\Delta_{\rm{quantum}})-1)\label{exp0},
\end{align}
where we recall that this expression is multiplied by on-shell conditions for the incoming particles. 
For clarity, we are emphasizing the distinction between writing the Fourier-transform $\tilde {\mathcal A}(b, p_1,p_2)$ as the exponentiated eikonal phase (which is incorrect) and Eq.~\eqref{exp0}. Since $\chi_{\rm {av}}(P_1,P_2,b) $ is $q$-dependent as argued above,\footnote{Since $\delta(p_1^2+m^2)$ is written in terms of $P_1$ and $q$,  $q$ and $b$ are not conjugate variables.  In the next sections we will include the mass-shell Dirac delta-functions as part of the the Lorentz-invariant integration measure over the incoming  wave packets. 
} the Fourier-transform of the scattering amplitude, $\tilde {\mathcal A}$, is not the same as $e^{i\chi_{\rm {av}}(P_1,P_2,b)}$ (up to quantum corrections).

There is an alternative route, which we call ``incoming eikonal", to distinguish it from the previous ``averaged eikonal".
Considering for simplicity the case when the soft mediators are scalars, we have
\begin{align}
 \expval{\prod_{i=1}^N e^{i \bar{k_i} \cdot(P \tau_i+\hat{x}(\tau_i))}} &= \expval{\prod_{i=1}^N e^{i \bar{k_i} \cdot(p_1 \tau_i+\hat{x}(\tau_i))}e^{i(\hbar/2) \bar k_i \cdot (\sum_{j=1}^N \bar k_j) \tau_i}}\nonumber \\
&=\expval{\prod_{i=1}^N e^{i \bar{k_i} \cdot(p_1 \tau_i+\hat{x}(\tau_i))}} e^{i (\hbar/2) \sum_{i,j=1}^N \bar k_i\cdot \bar k_j \tau_i}.
\end{align}
At this point we note that the last exponential factor can be absorbed by modifying the worldline $\langle xx\rangle$ contraction
\begin{align}
     \left\langle\hat x^\mu\left(\tau_i\right) \hat x^\nu\left(\tau_j\right)\right\rangle_{\rm{in}}=-\frac{i}{2} \eta^{\mu \nu}\hbar \bigg(\left|\tau_i-\tau_j\right|
+{\tau_i+\tau_j}\bigg).\label{newwlcontraction}
\end{align}
 This  correlation is similar to the retarded Green's function\footnote{Note that \eqref{newwlcontraction} evaluates to $-i\eta^{\mu\nu}\hbar \,\text{max}(\tau_i,\tau_j)$.} introduced in \cite{Mogull:2020sak} which is 
$\langle x^\mu(\tau_i)x^\nu (\tau_j)\rangle_{\rm{ret}} \sim \eta^{\mu\nu}(|\tau_i-\tau_j|+\tau_i-\tau_j)$.  The difference is in the homogeneous solution: $\tau_i-\tau_j$ for the retarded Green's function vs $\tau_i+\tau_j$  for the incoming Green's function. Clearly,  the latter is not translation invariant.  The same Green's function as in \eqref{newwlcontraction} has appeared in \cite{Bastianelli:2025xne} as a half-line Dirichlet-Neumann Green's function.

 The new $\expval{\dot x x}_\text{in}$ contractions modify the vertex pre-factors for QED and gravity by replacing  the averaged momentum $P^\mu$ with the incoming momentum $p^\mu$.
After implementing this  redefinition of the worldline Green's function,  the worldline factorization and the subsequent amplitude factorization holds. The scattering amplitude  is obtained from the same WQFT diagrams  as before, with the same $\hbar$ counting, but now the vertices are 
\begin{equation}
    \hat{V}(\bar k, \tau)=\left(\begin{array}{c}
                -i \bar{g} \\
                -\frac{i}\hbar \bar{Q} \varepsilon_\mu (p_a^\mu+\dot{\hat{x}}^\mu(\tau)) \\
                -\frac{i}{2\hbar} \bar{\kappa} \varepsilon_{\mu \nu}\left(p_a^\mu+\dot{\hat{x}}^\mu(\tau)\right)\left(p_a^\nu+\dot{\hat{x}}^\nu(\tau)\right)
            \end{array}\right) e^{i \bar{k} \cdot(b+p_a \tau+\hat{x}(\tau))}, \qquad  a=1,2%p_{a=1,2}=\text{ incoming momentum }
\end{equation}
where $p_a^\mu$ are the incoming momenta, and where the worldline contractions are replaced by the expression in \eqref{newwlcontraction}. Now we have
\begin{align}
    i\mathcal A(p_1,p'_1,p_2,p'_2)=\int_b e^{-i\bar q\cdot b} \qty(e^{i\chi_{\rm{in}}(p_1,p_2,b)}(1+i\Delta_{\rm{in}})-1)\label{inc},
\end{align}
where $\Delta_{\rm{in}}$ denotes quantum corrections to the classical eikonal.
Since the incoming on-shell  constraints $\delta(p_a^2+m_a^2)$ with $a=1,2$, which are implicit in \eqref{inc} are $q$-independent, then $q^\mu$ and $b^\mu$ are conjugate variables. And now we can write an exponentiation of the Fourier-trnasform of the scatteirng amplitude as in  \eqref{expeik}:
\begin{align}
i\tilde {\mathcal A}(b)= \exp(i(\chi_{\rm{in}}+\Delta_{\rm{in}}))-1.
\end{align}
Note  that in the incoming organization of the eikonal using \eqref{newwlcontraction},  the worldline vertex operators have self-correlations. In the language of diagrmmatic expansion, there are links not just between different vertices on the worldline, but there are additional links connecting a vertex to itself. Nonetheless, each link brings a factor of $\hbar$. Only those diagrams which are minimally linked contribute to the classical eikonal~\cite{Ajith:2024fna}. 

\section{Saddles}\label{sect:saddles}

In this section we clarify the connection between the scattering amplitudes, the incoming and averaged eikonals and observables. From this moment we set $\hbar =1$ using the WQFT rules introduced earlier.

\subsection
{Non-relativistic Quantum Mechanics}

Consider scattering on a heavy source.  Then we can track only one worldline, that of the probe.  We take the probe incoming state to be given by a wave packet localized in momentum
\begin{align}\label{eq:in-Psi}
\Psi_{\rm{in}}(p)=\mathcal N e^{-\sigma (\vec p-\vec p_0)^2-i\vec p\cdot\vec x_0}
\end{align}
where $\sigma$ characterizes the width of the Gaussian function and $\mathcal N$ is a normalization coefficient.
The probe outgoing state will be given by
\begin{align}
    \Psi_{\rm{out}}(\vec {p}\,')=\mathcal N\int_{\vec p}\int_{\vec b}\, e^{-i(\vec p\,'-\vec p)\cdot \vec b}e^{-\sigma(\vec p-\vec p_0)^2-i\vec p\cdot\vec x_0}\left\{
    \begin{matrix}
      e^{i\chi_{\rm{in}}(\vec p,\vec b)}  \\
      e^{i\chi_{\rm{av}}(\tfrac{\vec p+\vec p\,'}{2},\vec b)}
    \end{matrix}\right.
\end{align}
where the two eikonal phases are computed with the WQFT rules introduced in the previous section. The mediators are massless (we are considering scattering on a long-range central potential). 

Once the outgoing state is known we can compute the average value of the outgoing momentum
\begin{align}
    \langle \vec p\,'\rangle =\frac{ \int_{\vec p\,'} \Psi^*_{\rm{out}}(\vec p\,') \vec p\,' \Psi_{\rm{out}}(\vec p\,')}{\int_{\vec p\,'}\Psi^*_{\rm{out}}(\vec p\,')\Psi_{\rm{out}}(\vec p\,')}
\label{outp}\end{align}
in a saddle approximation.   Note that the saddle equations are common to both the numerator and denominator.

\subsubsection{Incoming saddle and eikonal}

First, let's consider the incoming saddle.  We denote by $(\pm)$ the integration variables for the two bra- ket- outgoing  states.  
We rewrite the factor of $\vec p\,'$ in the numerator as a derivative with respect to $\vec b^{(+)}$ acting on $\exp(-i\vec p{}'\cdot\vec b^{(+)})$ and integrate by parts.  Next, evaulate the $\vec p\,'$ integral.  This leads to the identification of the bra- ket- auxuliary variables $\vec b^{(+)}=\vec b^{(-)}=\vec b$.

Define average and difference momenta for the bra and ket incoming states.  The average is localized by the Gaussian wave packet at $\vec p_0$. The difference, $\Delta \vec p=\vec p^{(+)}-\vec p^{(-)}$ enters in the bra-ket exponent  as $\exp(-\tfrac{1}{2}\sigma \Delta\vec p^2-i\Delta \vec  p\cdot\vec x_0)$ and in the remaining integrand as $\exp(i\Delta \vec p\cdot \vec b+i\grad_p \chi_{\rm in}(\vec p_0,\vec b)\Delta\vec  p+\dots)$.  Then after integrating over $\Delta \vec p$ by completing squares, the resulting Gaussian gives the localization for the common $\vec b$ auxiliary Fourier variable, $-\vec x_0+\vec b+\grad_p \chi_{\rm in}(\vec p_0, \vec b)=0$.  
The expectation value of $\vec p\,'$ is equal to $\vec p_0+\grad_b \chi_{\rm in}$.

Summarizing, the incoming saddle equations are:
\begin{align}
    \vec q_*=\langle \vec p\, '\rangle-\vec p_0=\grad_b\chi_{\rm{in}}(\vec p_0,\vec b_*)\\
    \vec x_0=\vec b_* +\grad_p \chi_{\rm{in}}(\vec p_0,\vec b_*)
\end{align}
where we used the subscript $*$ to denote evaluating the on the saddle solution.

Next, we turn our attention to computing the incoming eikonal for a central long range potential. Working order-by-order in perturbation theory we compute the incoming eikonal $\chi_{L,\rm{in}}$  where  $L$ denotes the loop order.

Explicitly,
\begin{align}
    \chi_{0,\rm{in}}&=- \bar g \int d\tau \int_{\vec k} \frac{1}{\vec k^2} e^{i\vec k\cdot(\vec b+\vec p\tau)}=-\frac{\bar g}{4\pi}\int d\tau \frac{1}{\sqrt{(\vec b+\vec p\tau)^2}}\nonumber\\
    &=-\frac{\bar g}{4\pi} \int d\tau\frac{1}{\sqrt{ b_\perp^2+(z+p\tau)^2}}=-\frac{\bar g}{4\pi} \frac{1}{p}
    \int d\sigma\frac{1}{\sqrt{b_\perp^2+\sigma^2}}
\label{eikin00}
\end{align}
where we decomposed $\vec b$ into a longitudinal $z$ component and a perpendicular component $\vec b_\perp$ relative to the incoming momentum $\vec p$. Note that $\vec b_{\perp}$ and $z$ are dependent on $\vec p$. 
The integral in \eqref{eikin00} is divergent (the usual IR divergence present in long-range forces at tree level).  Introducing a $\pm b_{\max}$ regulator cut-off we have
\begin{align}
     \chi_{0,\rm{in}}(p,b_\perp,z)&=-\frac{\bar g}{4\pi}\frac{2}{p}\log\frac{b_{\max}}{b_\perp}
\end{align}
 Moving on to one loop, the classical WQFT diagram has two mediator interactions with the worldline and an $\expval{xx}$ worldline contraction (computed with the incoming WQFT rule)  connecting the two vertices. This yields:
 \begin{align}
     \chi_{1,\rm{in}}=-\frac 12\bar g^2 \int d\tau_1 \int d\tau_2 \int_{\vec k_1} \frac{1}{\vec k_1^2} \int_{\vec k_2} \frac{1}{\vec k_2^2} e^{i\vec k_1\cdot(\vec b+\vec p\tau_1)}e^{i\vec k_2\cdot(\vec b+\vec p\tau_2)}\vec k_1\cdot \vec k_2  \frac 12 \left(|\tau_1-\tau_2|+\tau_1+\tau_2\right)
 \end{align}
 The $\vec k_{1,2}$ integrals can be evaluated as before\footnote{The incoming eikonal is finite at one and two-loop order, and we have the luxury of evaluating the integrals in a regulator independent way. For the averaged eikonal we will see that the loop integrals remain divergent. We use dimensional regularization to regularize those integrals.} and obtain
 \begin{align}
     &\frac 14 \left(\frac{\bar g}{4\pi}\right)^2 \int d\tau_1 \int d\tau_2 \grad_b\left
     ( \frac{1}{\sqrt{b_\perp^2+(z+p\tau_1)^2}}  \right) 
 \cdot \grad_b\left
     ( \frac{1}{\sqrt{b_\perp^2+(z+p\tau_2)^2}}  \right)
    \left(|\tau_1-\tau_2|+\tau_1+\tau_2\right)\nonumber\\
 &=\frac 14\left(\frac{\bar g}{4\pi}\right)^2\frac{1}{p^3}\int d\sigma_1\int d\sigma_2\bigg(    \frac{\vec b_\perp+\hat p\sigma_1}{\sqrt{(b_\perp^2+\sigma_1^2)^3}}\bigg)\cdot \bigg(    \frac{\vec b_\perp+\hat p\sigma_2}{\sqrt{(b_\perp^2+\sigma_2^2)^3}}\bigg)\left(|\sigma_1-\sigma_2|+\sigma_1+\sigma_2-2z\right)
 \nonumber\\
 &=\frac 14\left(\frac{\bar g}{4\pi}\right)^2\frac{1}{p^3} \int d\sigma_1\int d\sigma_2\frac{b_\perp^2+\sigma_1\sigma_2}{\sqrt{(b_\perp^2+\sigma_1^2)^3}\sqrt{(b_\perp^2+\sigma_2^2)^3}}\left(|\sigma_1-\sigma_2|+\sigma_1+\sigma_2-2z\right)
\end{align}
where $\hat p$ is a unit vector in the direction of $\vec p$. Here, we emphasize that $\sigma_i$ are transformed time variables, distinct from wave packet spread $\sigma$ which appears in Eq.~\eqref{eq:in-Psi} and in subsequent sections. The only non-zero term is the one proportional to $z b_\perp^2$. 
Finally we get
 \begin{align}
     \chi_{1,\rm{in}}(p,b_\perp,z)=-\left(\frac{\bar g}{4\pi}\right)^2\frac{2z}{b_\perp^2 p^3}
 \end{align}

\subsubsection{Averaged saddle and eikonal}

Next, consider the averaged  eikonal saddle for \eqref{outp}. 
In particular,  the averaged eikonal  is such that
\begin{align}
    \chi_{\rm{av}}(\vec P,\vec b)=\chi_{\rm{av}}(\vec P^2,\vec b_\perp^2)\equiv \chi_{\rm{av}}(P,b_\perp)
\end{align}
where transversality is with respect to the averaged momentum $\vec P$. This follows from the translation invariance of the $\expval{xx}$ contractions on the infinite line which yields a Dirac delta constraint $\vec P\cdot \sum_i \vec k_i=0$. As such the component of $\vec b$ along the averaged momentum $\vec P$ does not contribute, and we are left with $\vec b_\perp$ dependence only.  Further use of rotational invariance for the central potential interaction means that the averaged eikonal has only $\vec P^2, \vec b_\perp^2$ dependence (since $\vec P\cdot \vec b_\perp=0$).

 The longitudinal $\vec b^{(\pm)}\cdot \vec P^{(\pm)}/P^{(\pm)}$ integrals yield Dirac-delta constraints $\delta(\vec P^{(\pm)}\cdot \vec q^{(\pm)})$. This implies that $|\vec p\,'| = |\vec p^{(+)}|=|\vec p^{(-)}|$, which is nothing but energy conservation for the ket and bra outgoing states. The remaining $\vec b_\perp$ integrals yield same form \sid{for the}  saddles, yielding $\vec q_\perp^{(\pm)}=\grad_{b_\perp} \chi_{\rm{av}}^{(\pm)}$.
Next we perform the bra- and ket-difference momentum integrals \begin{align}
\int d\delta \vec p^{(\pm)} &\delta((\vec p_0+\delta \vec p^{(\pm)})^2-\vec p\,'{}^2)
\exp(-\sigma \delta \vec p^{(\pm)}{}^2)
\nonumber\\
 &\times \exp(\pm i \delta \vec p^{(\pm)}\cdot (\grad_p (\chi_{\rm av} (\frac{|\vec p_0+\vec p{}\,'|}2, b_{\perp*}^\pm ) -\vec q^{(\pm)} \cdot \vec b_{\perp*})-\vec x_0)),
\end{align}  where $\delta \vec p^{(\pm)}=\vec p^{(\pm)}-\vec p_0$.  To leading order, we approximate the Dirac delta by $\delta(2 \vec p_0\cdot \delta \vec p^{(\pm)})$ and then we perform the integral over the transverse $\delta\vec p^{(\pm)}$ by completing the square.  The remaining $\vec{p}'$ integral localizes on the resulting Gaussian.

Summarizing, the averaged saddle is given by:
 \begin{align}
   & \vec q_* = \frac{\vec b_\perp}{b_\perp}\partial_{b_{\perp}}
 \chi_{\rm{av}}(P_,b_{\perp})\bigg|_{b_{\perp*}, q_*}\label{avsaddle1}\\
&\vec b_J=(1-\frac{\vec p_0}{p_0^2} \vec p_0 \cdot) \grad_p[-\vec q \cdot \vec b_{\perp}+\chi_{\rm{av}}(P,b_{\perp})]\bigg|_{p_0, b_{\perp*}, q_*}\label{avsaddle2}
\\
&\vec P_*=\vec p_0+\frac {\vec {q_*}}2, \qquad  \vec P_*\cdot \vec q_*=0, \qquad \vec P_*\cdot\vec b_{\perp*}=0\label{avsaddle3}
 \end{align}
 where in \eqref{avsaddle2}, $\grad_p$ is taken at fixed $\vec p\,'$ and we recall that $\vec b_J= (1-\frac{\vec p_0}{p_0^2} \vec p_0\cdot) \vec x_0$.   Also note that $b_\perp$ is implicitly $\vec P$-dependent.

The tree level averaged eikonal is
 \begin{align}
     \chi_{0,\rm{av}}(P,b_\perp)=-\frac{\bar g}{4\pi} \frac{2}P\log\frac {b_{\max}}{b_\perp}
 \end{align}
 where, in the context of the average eikonal,  $b_\perp$ is the magnitude of $\vec b$ which is transverse to the average momentum $\vec P=(\vec p+\vec p\,')/2$.

 The one loop averaged eikonal is proportional to the dim reg $\epsilon$ regulator $d=3-2\epsilon$ and is zero in the limit $\epsilon\to0$. Nonetheless, this does not mean that the saddle solution is trivial, as we will see in section 
\ref{obsnrqm}.

%%%%%%%%%%%%%%%%%%%%%%%%%%%%%%%%%%%%
\subsection{Relativistic Saddles: Probe limit}

The incoming relativistic saddle follows a similar construction as in the previous section. There is an on-shell condition $\delta(p_{1,2}^2+m^2)$ part of the Lorentz invariant integration measure over incoming momenta. The incoming wave packet remains Gaussian and centered at $\vec p_0$. The Fourier variable $b_{1,2}^\mu$ is four-dimensional since it was introduced to enforce energy and momentum conservation. The on-shellness of the outgoing state is already accounted for by the eikonal kernel. Since the source is static we have $E=\sqrt{\vec p^2+m^2}=E'=\sqrt{\vec p'{}^2 +m^2}$. As a result, the incoming saddle equations are given by
\begin{align} &q_*^\mu=\frac{\partial}{\partial b_\mu}\chi_{\rm{in}}(p^2,p\cdot b, b^2)\bigg|_{p=(E_0, \vec p_0), b=b_*}\\
    &\vec x_0=\grad_p\left(-q\cdot b_* +\chi_{\rm{in}}(p^2,p\cdot b, b^2)\right)\bigg|_{p=(E_0, \vec p_0), b=b_*}\\
    &E_0=\sqrt{\vec p_0^2+m^2}  
\end{align}
where $q=p'-p$ and $p'$ is held fixed when differentiating with respect to $\vec p$ . Since
\begin{align}
    (p_0+q_*)\cdot (p_0+q_*)+m^2=0,
\end{align} the incoming eikonal must satisfy
\begin{align}
   { 2 \,} p_0^\mu \frac{\partial\,\chi_{\rm{in}}}{\partial b^\mu}+\frac{\partial \,\chi_{\rm{in}}}{\partial b_\mu}\frac{\partial\,\chi_{\rm{in}}}{\partial b^\mu}=0\label{osout}.
\end{align}

The relativistic averaged eikonal depends on $\chi_{\rm{av}}(P_{\rm{probe}}^2, b^2)$, with $b\cdot P_{\rm{probe}}=b\cdot P_{\rm{source}}=0$.  The latter means that $b^0=0$ since  we work in  rest frame of the source, and the former imposes $\vec b\cdot\vec P_{\rm probe}\equiv \vec b\cdot\vec P=0$. We make this manifest by writing $\chi_{\rm{av}}=\chi_{\rm{av}}(\vec P_{\rm{probe}}^2,  \vec b_\perp^2
)$, where for simplicity we dropped the dependence on the heavy source and we will drop the "probe" subscript. The relativistic averaged saddle equations are
\begin{align}
q_*^\mu=\frac{\partial \chi_{\rm{av}}(\vec P^2,\vec b_\perp^2)}{\partial b_\mu}\bigg|_{P_*, b_{\perp*}}\Rightarrow \qquad q_*^0=0, \qquad \vec q_*\cdot \vec P_*=0,
\end{align}
which reduces to \eqref{avsaddle1},
together with \eqref{avsaddle2} and the transversality condition $\vec b_{\perp*}\cdot \vec P_*=0$.

\subsection{Relativistic eikonals: Probe limit}\label{sect:probe-eikonals}

We now present the classical incoming and averaged eikonal phases in
scalar Yukawa theory and scalar QED through two loops. We continue to
work in the probe limit, $m_1\ll m_2$, with particle~2 treated as a
static source. We consider the conservative scattering of the probe in
the external field generated by the source.

We compute the eikonal phases by contracting the worldline vertex
operators according to the rules introduced in Sect.~\ref{sect:eikonals}
and integrating over the worldline parameters. We use
\texttt{LiteRed2} \cite{Lee:2012cn,Lee:2013mka} to reduce the resulting loop integrals to a set of
master integrals by means of integration-by-parts (IBP) identities. 
We evaluate the master integrals using the method of differential
equations where necessary.

An additional complication arises in the calculation of the incoming
eikonal. The terms proportional to $\tau_i+\tau_j$ in the modified
worldline contraction~\eqref{newwlcontraction} give rise to derivatives
of Dirac delta functions upon integration over the worldline parameters.
We must account for these derivatives when setting up the IBP reduction.

We adopt the conventions of Appendix~\ref{sect:conventions} and recall that
\begin{align*}
 p_a^\mu &= m_a u_a^\mu, &
 \gamma &= -u_1\cdot u_2, &
 \rho &= \sqrt{\gamma^2-1},\\
 P_a^\mu &= M_a\bar u_a^\mu, &
 \bar\gamma &= -\bar u_1\cdot\bar u_2, &
 \bar\rho &= \sqrt{\bar\gamma^2-1},
\end{align*}
where $P_a=(p_a+p'_a)/2$ and $M_a=\sqrt{-P_a^2}$ as in~\eqref{eq:definitions}.

As in the non-relativistic case, we denote by $b_\perp$ the magnitude
of the transverse component of the Fourier variable $b^\mu$.
The transversality conditions in the two organizations are
\begin{align*}
 b_\perp\cdot p_1=b_\perp\cdot p_2 &= 0
 &&\text{(incoming)},\\
 b_\perp\cdot P_1=b_\perp\cdot P_2 &= 0
 &&\text{(averaged)}.
\end{align*}
In the rest frame of the source, $u_2^\mu=(1,\vec 0)$, we have
\begin{align*}
 p_1^\mu &= (E_1,\vec p), &
 p\equiv|\vec p| &= m_1\rho,\\
 P_1^\mu &= (E_1,\vec P), &
 P\equiv|\vec P| &= M_1\bar\rho,
\end{align*}
with $E_1=m_1\gamma=M_1\bar\gamma$. For the incoming eikonal, we
further decompose the spatial Fourier variable as
\begin{equation*}
 \vec b=\vec b_\perp+z\hat p,
 \qquad z=\vec b\cdot\hat p.
\end{equation*}
The averaged eikonal is independent of the component of $\vec b$
along $\vec P$, as discussed in the preceding subsection.

For convenience, we introduce two functions that appear in the
dimensionally regularized expressions,
\begin{align*}
 F_\epsilon(b_\perp)
 &= (\pi b_\perp^2)^\epsilon\Gamma(1-\epsilon),\\
 G_\epsilon(b_\perp)
 &= \frac{(2\pi b_\perp^2)^{2\epsilon}}{\pi}
    \frac{\Gamma\left(\frac12-\epsilon\right)
          \Gamma\left(\frac12-2\epsilon\right)}
         {\Gamma(1-\epsilon)}.
\end{align*}
Both functions approach unity as $\epsilon\to0$.

\subsubsection{Scalar Yukawa}\label{sect:probe-eikonals-yukawa}
Let us proceed first with scalar Yukawa theory.
We use the scalar vertex operator introduced in Sect.~\ref{sect:eikonals},
with coupling $-i\gb$ on each worldline.

\paragraph*{Leading order (tree-level):}
The tree-level incoming and averaged eikonals are
\begin{align*}
 \chi_{0,\rm in}
 &=-\frac{\gb^2}{4\pi m_1m_2\rho}
    \frac{F_\epsilon(b_\perp)}{\epsilon},\\
 \chi_{0,\rm av}
 &=-\frac{\gb^2}{4\pi M_1M_2\bar\rho}
    \frac{F_\epsilon(b_\perp)}{\epsilon}.
\end{align*}

To compare with the non-relativistic calculation in~\eqref{eikin00},
we express the tree-level incoming eikonal in the rest frame of the
source. For this comparison, we subtract the value of the phase at
the same infrared reference scale $b_{\max}$ used in the non-relativistic
calculation. Taking $\epsilon\to0$, we obtain
\begin{equation}
 \chi_{0,\rm in}(p,b_\perp)
 =-\frac{\gb^2}{2\pi m_2p}\ln\frac{b_\perp}{b_{\max}}.
 \label{eq:probe-yukawa-in-tree}
\end{equation}
We recall that the corresponding non-relativistic incoming eikonal is
\begin{equation*}
 \chi_{0,\rm in}^{\rm NR}(p,b_\perp)
 =\frac{\gb_{\rm NR}}{2\pi p}\log\frac{b_\perp}{b_{\max}},
\end{equation*}
where we denote the coupling in~\eqref{eikin00} by $\gb_{\rm NR}$
to distinguish it from the relativistic coupling. The two expressions
agree upon identifying
\begin{equation*}
 \gb_{\rm NR}=-\frac{\gb^2}{m_2}.
\end{equation*}
The factor of $1/m_2$ arises from the integration over the worldline
parameter of the static source,
\begin{equation*}
 \int_{-\infty}^{\infty}d\tau_2\,e^{ik\cdot p_2\tau_2}
 =\frac{2\pi}{m_2}\delta(k^0).
\end{equation*}
The same identification relates the relativistic and non-relativistic
averaged eikonals at tree level.

\paragraph*{Next-to-leading order (one-loop):}
At one loop, we find
\begin{align*}
 \chi_{1,\rm in}
 &=-\frac{\gb^4}{8\pi m_1^3m_2^2\rho^3 b_\perp}
    \left[
      \epsilon G_\epsilon(b_\perp)
      +\frac{z}{\pi b_\perp}F_\epsilon^2(b_\perp)
    \right]\\*
 &=-\frac{\gb^4 z}{8\pi^2m_1^3m_2^2\rho^3b_\perp^2}
    +\Order(\epsilon),\\[4pt]
 \chi_{1,\rm av}
 &=-\frac{\gb^4}{8\pi M_1^3M_2^2\bar\rho^3 b_\perp}
    \epsilon G_\epsilon(b_\perp)
   =\Order(\epsilon).
\end{align*}
In the rest frame of the source, the incoming eikonal reduces to
\begin{equation}
 \chi_{1,\rm in}(p,b_\perp,z)
 =-\frac{\gb^4}{8\pi^2m_2^2}
   \frac{z}{b_\perp^2p^3}+\Order(\epsilon).
 \label{eq:probe-yukawa-in-one-loop}
\end{equation}
The tree-level coupling relation gives the non-relativistic result
\begin{equation*}
 \chi_{1,\rm in}^{\rm NR}(p,b_\perp,z)
 =-\left(\frac{\gb_{\rm NR}}{4\pi}\right)^2
   \frac{2z}{b_\perp^2p^3}.
\end{equation*}
The one-loop averaged eikonal vanishes in the limit $\epsilon \rightarrow 0$, in agreement with the non-relativistic calculation.

\paragraph*{Next-to-next-to-leading order (two-loop):}
At two loops, the incoming and averaged eikonals are
\begin{align*}
 \chi_{2,\rm in}
 &=\frac{\gb^6}{64\pi^3m_1^5m_2^3\rho^5b_\perp^2}
   \left(1+\frac{4z^2}{b_\perp^2}\right)+\Order(\epsilon),\\[4pt]
 \chi_{2,\rm av}
 &=\frac{\gb^6}{128\pi^3M_1^5M_2^3\bar\rho^5b_\perp^2}
   \left[\frac1\epsilon+3\gamma_E+3\log(\pi b_\perp^2)\right]
   +\Order(\epsilon).
\end{align*}
In terms of the spatial momentum of the probe in the rest frame of
the source, the two-loop incoming eikonal takes the form
\begin{equation}
 \chi_{2,\rm in}(p,b_\perp,z)
 =\frac{\gb^6}{64\pi^3m_2^3p^5b_\perp^2}
   \left(1+\frac{4z^2}{b_\perp^2}\right)+\Order(\epsilon).
 \label{eq:probe-yukawa-in-two-loop}
\end{equation}
We observe that the incoming eikonal is finite at two loops, while the
averaged eikonal contains an infrared pole with a nontrivial dependence
on both $b_\perp$ and the averaged momentum.

\subsubsection{Scalar QED}\label{sect:probe-eikonals-qed}

We next consider scalar QED, with $Q_1$ and $Q_2$ denoting the electric
charges of the probe and the source, respectively. We use the photon
vertex operators and the corresponding worldline contractions introduced
in Sect.~\ref{sect:eikonals}.

\paragraph*{Leading order (tree-level):}
The tree-level eikonals are
\begin{align*}
 \chi_{0,\rm in}
 &=\frac{Q_1Q_2\gamma}{4\pi\rho}
   \frac{F_\epsilon(b_\perp)}{\epsilon},\\
 \chi_{0,\rm av}
 &=\frac{Q_1Q_2\bar\gamma}{4\pi\bar\rho}
   \frac{F_\epsilon(b_\perp)}{\epsilon}.
\end{align*}
In the rest frame of the source, the incoming eikonal becomes
\begin{equation*}
 \chi_{0,\rm in}(p,b_\perp)
 =\frac{Q_1Q_2E_1}{2\pi p}\log\frac{b_\perp}{b_{\max}},
\end{equation*}
where we have used the same infrared subtraction as
in~\eqref{eq:probe-yukawa-in-tree}.

In the non-relativistic limit, $E_1\simeq m_1$, we recover the
tree-level result of the non-relativistic calculation upon identifying
\begin{equation*}
 \gb_{\rm NR}=m_1Q_1Q_2.
\end{equation*}
Notice that the momentum dependence of the photon vertex cancels the
factor of $1/m_2$ arising from the worldline integration of the static
source.

\paragraph*{Next-to-leading order (one-loop):}
At one loop, we obtain
\begin{align*}
 \chi_{1,\rm in}
 &=\frac{Q_1^2Q_2^2}{32\pi m_1\rho^3b_\perp}
   \left[
     (\rho^2-4\epsilon\gamma^2)G_\epsilon(b_\perp)
     -\frac{4\gamma^2z}{\pi b_\perp}F_\epsilon^2(b_\perp)
   \right]\\*
 &=\frac{Q_1^2Q_2^2}{32\pi m_1\rho b_\perp}
   -\frac{Q_1^2Q_2^2\gamma^2z}{8\pi^2m_1\rho^3b_\perp^2}
   +\Order(\epsilon),\\[4pt]
 \chi_{1,\rm av}
 &=\frac{Q_1^2Q_2^2}{32\pi M_1\bar\rho^3b_\perp}
   \left(\bar\rho^2-4\epsilon\bar\gamma^2\right)
   G_\epsilon(b_\perp)\\*
 &=\frac{Q_1^2Q_2^2}{32\pi M_1\bar\rho b_\perp}
   +\Order(\epsilon).
\end{align*}
In the rest frame of the source, these expressions reduce to
\begin{align*}
 \chi_{1,\rm in}(p,b_\perp,z)
 &=\frac{Q_1^2Q_2^2}{32\pi p b_\perp}
   -\frac{Q_1^2Q_2^2E_1^2z}{8\pi^2p^3b_\perp^2}
   +\Order(\epsilon),\\
 \chi_{1,\rm av}(P,b_\perp)
 &=\frac{Q_1^2Q_2^2}{32\pi P b_\perp}+\Order(\epsilon).
\end{align*}
The term proportional to $z$ in the incoming eikonal reproduces the
non-relativistic result at leading order in $p/m_1$, with the same
identification of the coupling as at tree level. The additional term
proportional to $1/b_\perp$ is a relativistic correction. This term
is present in both organizations and gives rise to a nonvanishing
one-loop averaged eikonal in four-dimensions.

\paragraph*{Next-to-next-to-leading order (two-loop):}
At two loops, we find
\begin{align*}
 \chi_{2,\rm in}
 &=-\frac{Q_1^3Q_2^3\gamma}{64\pi^3m_1^2\rho^5b_\perp^2}
    \left[
      2\gamma^2-1-\pi\rho^2\frac{z}{b_\perp}
      +4\gamma^2\frac{z^2}{b_\perp^2}
    \right]
    +\Order(\epsilon),\\[4pt]
 \chi_{2,\rm av}
 &=-\frac{Q_1^3Q_2^3\bar\gamma}
          {128\pi^3M_1^2\bar\rho^5b_\perp^2}
    \left[
      \bar\gamma^2\left(\frac1\epsilon+3\gamma_E+3\log(\pi b_\perp^2)\right)
      +2\bar\rho^2
    \right]
    +\Order(\epsilon).
\end{align*}
In the rest frame of the source, the incoming eikonal can equivalently
be written as
\begin{equation*}
 \chi_{2,\rm in}(p,b_\perp,z)
 =-\frac{Q_1^3Q_2^3E_1}{64\pi^3p^5b_\perp^2}
   \left[
     E_1^2+p^2-\pi p^2\frac{z}{b_\perp}
     +4E_1^2\frac{z^2}{b_\perp^2}
   \right]
   +\Order(\epsilon).
\end{equation*}
For later convenience, we define $g=Q_1Q_2/(4\pi)$ when discussing the
scalar QED saddle solutions in Sect.~\ref{sect:observables}.

As in scalar Yukawa theory, the incoming eikonal is finite at one and
two loops, while the averaged eikonal develops a $b_\perp$-dependent
infrared divergence at two loops.

\paragraph*{Consistency check:}
We verify that the incoming eikonals in both theories satisfy the
outgoing on-shell condition~\eqref{osout}. In the rest frame of the
source, this condition reads
\begin{equation*}
 2p\frac{\partial\chi_{\rm in}}{\partial z}
 +\left(\frac{\partial\chi_{\rm in}}{\partial b_\perp}\right)^2
 +\left(\frac{\partial\chi_{\rm in}}{\partial z}\right)^2=0.
\end{equation*}
Expanding order by order in perturbation theory, we obtain
\begin{align*}
 \partial_z\chi_{0,\rm in}
 &=0,\\
 2p\,\partial_z\chi_{1,\rm in}
 &=-\left(\partial_{b_\perp}\chi_{0,\rm in}\right)^2,\\
 p\,\partial_z\chi_{2,\rm in}
 &=-\partial_{b_\perp}\chi_{0,\rm in}\,
    \partial_{b_\perp}\chi_{1,\rm in}.
\end{align*}
These relations are readily verified using the results given above.
In particular, the longitudinal dependence of the incoming eikonal is
essential for satisfying the outgoing on-shell condition beyond tree level.

In Sect.~\ref{sect:observables}, we examine how the incoming and averaged
eikonals enter their respective saddle equations and how the physical
momentum transfer and scattering angle are obtained from the saddle
solutions.

%%%%%%%%%%%%%%%%%%%%%%%%%%%%%%%%%%%%%%%%%%%%%
\section{Observables: Solving the saddles} \label{sect:observables}

In this section we solve the incoming and averaged saddles order by order in perturbation theory.  We are working in the probe limit for simplicity. In Sect.~\ref{sect:beyond-probe}, we will work out as an example the transferred momentum in a relativistic 2-into-2 scattering in scalar Yukawa and scalar QED up to two-loop, in the average organization. 

\subsection{Non-relativistic Quantum Mechanics}\label{obsnrqm}
To start, we consider the non-relativistic case.
\subsubsection{Incoming saddle and eikonal}

Let us begin with the incoming saddle equations. 
We introduce the notation:
\begin{align}
    \vec b_*=\vec b_{-1,*} + \vec b_{0,*}+\vec b_{1,*}+\dots\\
    \vec q_*= \vec q_{-1,*}+\vec q_{0,*}+\vec q_{1,*}+\dots
\end{align}
The $``-1,*"$ subscript means order zeroth order in perturbation theory saddle solution (in this section that means $\mathcal O(\bar g^0)$,  
$``0,*"$ subscript is a leading order (LO) contribution $\mathcal O(\bar g^1)$ to the saddle solution,  $``1,*"$ subscript  identifies the next-to-leading order  (NLO)  contribution to the solution etc.

To lowest order, we have
\begin{align}
    &\vec b_{-1,*}=\vec x_0\\
    &\vec b_{0,*}=-\grad_p\chi_{0,in}(\vec p_0,\vec b_{-1,*})=\left[-\frac{\bar g}{2\pi p}\frac{1}{b_{\perp}}\grad_p b_{\perp}-\frac{\bar g}{2\pi}\log\frac{b_\perp}{b_{max}}\grad_p \frac1 p\right]\bigg|_{\vec b=\vec b_{-1,*},\vec p=\vec p_0}
\end{align}
Using that 
\begin{align}
    b_\perp = \sqrt{\vec b^2-\left(\frac{\vec b\cdot\vec p}{p}\right)^2}
\end{align} we have
\begin{align}
    \grad_p b_{\perp}=-\frac{z}{pb_\perp}\vec b_\perp.
\end{align}
When substituting the solution to leading order we obtain
\begin{align}
    \vec b_{0,*}=\frac{\bar g}{2\pi p_0^3}\log\frac {b_J}{b_{max}}\vec p_0+\frac{\bar g}{2\pi p_0^2}\frac{x_{0 \parallel}}{b_J^2}\vec b_J,
\end{align}
where we used the common notation $b_J$ for the impact parameter transverse to classical incoming momentum $p_0$:
\begin{align}
    \vec b_J\equiv \vec x_0- \vec p_0 \frac{\vec x_0\cdot \vec p_0}{p_0^2}.
\end{align}
For the momentum transferred, to lowest order, we have:
\begin{align}
    &\vec q_{-1, *}=0\\
    &\vec q_{0,*}=\grad_b\chi_{0,\rm in}\bigg|_{\vec b=\vec b_{-1,*},\vec p=\vec p_0}=\frac{\bar g}{2\pi p}\frac{\vec b_\perp}{b_\perp^2}\bigg|_{\vec b=\vec b_{-1,*},\vec p=\vec p_0}=\frac{\bar g }{2\pi p_0}\frac{\vec b_J}{b_J^2}%\\
   % &
    %{\color{blue}\vec q_{1,*}= \left[
   %  \grad_b\chi_{1,\rm in}
   %  +(\vec b_{0,*}\cdot\grad_b)\grad_b\chi_{0,\rm in}
  % \right]_{\vec b=\vec b_{-1,*},\,\vec p=\vec p_0}}
   \nonumber\\
    &\vec q_{1,*}= \grad_b\chi_{1,\rm in}\bigg|_{\vec b=\vec b_{-1,*},\vec p=\vec p_0}+\grad_b\chi_{0,\rm in}\bigg|_{\vec b=\vec b_{-1,*}+\vec b_{0,*},\vec p=\vec p_0, \,{{\rm terms \,of\,order}\, \gb^2}}\nonumber\\
    &=-\left(\frac{\bar g}{4\pi}\right)^2\bigg[\frac{2\vec p_0}{b_J^2 p_0^4}- \frac{4 \vec x_0\cdot \vec p_0 \,\vec b_J}{b_J^4 p_0^4}\bigg]-\frac{\bar g^2}{(2\pi )^2 p_0^4 b_J^3 }\frac{\vec x_0\cdot \vec p_0\,\vec b_J}{b_J}\nonumber\\&=
-\left(\frac{\bar g}{4\pi}\right)^2\frac{2\vec p_0}{b_J^2 p_0^4},
\end{align}
where we used 
\begin{align}
    \grad_b b_\perp= \frac{\vec b}{b_{\perp}}-\frac{\vec b\cdot \vec p}{p^2 b_\perp}\vec p =\frac{\vec b_\perp}{b_\perp}.
\end{align}
This gives the scattering angle to one loop
\begin{align}
 \tan\Theta = \frac{q_{0,*}}{p_0+q_{1,*}}=\frac{\bar g}{2\pi p_0^2 b_J}.
\end{align}
We see that there is no one-loop correction to the tree level scattering angle. However, there will be a correction to two-loop order.

\subsubsection{Averaged saddle and eikonal}
Next, we solve the averaged saddle equations. To lowest order we have the straightforward solution
\begin{align}
    &\vec q_{0,*}=\frac{\bar g}{2\pi p_0 b_J^2}\vec b_J,\\
    &\vec b_{-1,\perp*}=\vec b_J.
\end{align}
At one loop, we have $\chi_{1,av}=0$. We also find
\begin{align}
    \grad_p b_\perp=\frac 12 \grad_P \sqrt {b^2-(\vec b \cdot\vec P)^2/P^2}=
    -\frac{1}{2b_\perp}\left(\frac{\vec b (\vec b\cdot \vec P)}{P^2}-\vec P \frac{(\vec b\cdot\vec P)^2}{P^4}\right)=-\frac{\vec b_\perp }{2b_\perp}\frac{\vec b\cdot \vec P}{P^2}\label{nablapb},
\end{align}
where we used that $\grad_p$ is evaluated at fixed $\vec p'$ and when acting on a function of $\vec P$ it can be traded off for $(1/2)\grad_P$.
When evaluating \eqref{nablapb} on the transverse $\vec b_{\perp*}$ (recall $\vec b_{\perp*}\cdot\vec P=0$) we get zero. Therefore,
\begin{align}
    \grad_p \chi_{0,av}=\frac{\bar g}{2 \pi}\grad_p (\frac{1}{P} \log\frac{b_\perp}{b_{max}})=-\frac{\bar g}{ 4\pi}\frac{\hat P}{P^2}\log\frac{b_\perp}{b_{max}}.
\end{align}
Substituting into the saddle equations and evaluating on the solution we obtain
\begin{align}
    0=(1-\frac{\vec p_0}{p_0^2}\vec p_0\cdot)(-\vec b_{0,\perp*}+\frac{\bar g}{ 4\pi}\frac{\vec P_{0,*}}{P_{0,*}^3}\log\frac{b_{-1,\perp*}}{b_{max}}).
\end{align}
Since the projector transverse to $\vec p_0$ projects out the term proportional to $\vec P_{0,*}=\vec p_0$, the component of $\vec b_{0,\perp*}$ transverse to  $\vec p_0$ vanishes, too. 
The longitudinal (parallel to $\vec p_0$) component is determined from the transversality to $\vec P_{*}$  
\begin{align}
   (\vec{b}_{-1,\perp *}+ \vec b_{0,\perp*})\cdot (\vec p_0+\frac 12 \vec q_{0,*})=(z \frac{\vec p_0} {p_0}+\vec b_J)\cdot (\vec p_0+\frac{\bar g}{4\pi p_0}\frac{\vec b_J}{b_J^2})=0,
\end{align}
which yields
\begin{align}
    z=-\frac{\bar g}{4\pi p_0^2}.
\end{align}
The saddle solution to this order is given by \begin{align}
    \vec b_{-1,\perp*}+\vec b_{0,\perp*}=\vec b_J-\frac{\bar g}{4\pi p_0^3}\vec p_0.
\end{align}
This is enough to let us determine the one-loop correction to momentum transferred
\begin{align}
    \vec q_{0,*}+\vec q_{1,*}=\frac{\bar g}{2\pi \sqrt{p_0^2+(q_{0,*}^2)/4}}\frac{\vec b_{-1,*\perp}+\vec b_{0,*\perp}}{(\vec b_{-1,*\perp}+\vec b_{0,*\perp})^2},
\end{align}
which yields
\begin{align}
    \vec q_{1,*}=-\frac{\bar g^2}{8\pi^2 p_0^4 b_J^2}\vec p_0,
\end{align}
in full agreement with the solution to the incoming saddle.

%%%%%%%%%%%%%%%%%%%%%%%%%%%%%%%%%%%%
\subsection{Scalar Yukawa: probe limit}
We begin by solving the relativistic incoming saddle equations in perturbation theory. As before, the saddle solution is denoted by a $*$ subscript.  At the tree level 
\begin{align}
&q_{0,*}^\mu=\frac{\partial\chi_{0,in}}{\partial b_\mu} = -\frac{\bar{g}^2}{2\pi m_2 |\vec p_0|}\frac{b_{-1\perp,*}^\mu}{b_{-1\perp,*}^2}\qquad \Rightarrow \qquad q_{0,*}^0=0,\qquad \vec q_{0,*}=-\frac{\bar{g}^2}{2\pi m_2|\vec p_0|}\frac{\vec b_J}{b_J^2} \\
&\vec x_0=\vec x_{0\parallel}+\vec b_J=\vec b_{-1,*},\qquad \vec b_{0,*}
=
-\frac{\bar{g}^2}{2\pi m_2}
\left[
\frac{x_{0\parallel}}
{p_0^2b_J^2}\vec b_J
+
\frac{\log\frac{b_J}{b_{max}}}{p_0^3}\vec  p_0
\right],
\end{align}
where we recall that $b_{\perp ,*}$ is a four-vector transverse to the heavy source four-momentum (which makes it a three-dimensional spatial coordinate), and transverse to $p_0^\mu$, the four-momentum of the probe. We notice that the on-shell condition \eqref{osout} is satisfied at the tree level.
At one loop level we need to include consistently to order $g^4$ the contribution of the tree eikonal evaluated on the tree $b$ saddle and the loop eikonal evaluated on the $\vec b_{-1,*}$ saddle solution. The transverse components of $\vec q_{1,*} $ cancel at this order:
\begin{align}
&\vec q_{1,*}
=
-\frac{\bar{g}^4}
{8\pi^2m_2^2|\vec p_0|^4b_J^2}
\vec p_0, 
\\
&\vec b_{1,*}
=
\frac{\bar{g}^4}{4\pi^2m_2^2}
\left[
\frac{\log\frac{b_J}{b_{max}}+\frac12}
{|\vec p_0|^4b_J^2}\vec b_J
-
\frac{x_{0\parallel}}
{2|\vec p_0|^5b_J^2}\vec p_0
\right].
\end{align}
In the same way, at the two loop we obtain:
\begin{align}
&\vec q_{2,*}
=
\frac{\bar{g}^6}
{32\pi^3m_2^3|\vec p_0|^5b_J^4}
\vec b_J,
\\
&\vec b_{2,*}
={}
\frac{\bar{g}^6}
{8\pi^3m_2^3}
\Bigg[
\frac{x_{0\parallel}}
{4|\vec p_0|^6b_J^4}\vec b_J
+
\frac{\log\frac{b_J}{b_{max}}+\frac14}
{2|\vec p_0|^7b_J^2}\vec p_0
\Bigg].
\end{align}
Notice that the momentum transferred is independent of $x_{0\parallel}$, as expected.
We can also check that to two-loop order,  the on-shell condition $
2\vec  p_0\cdot\vec  q_*
+{\vec  q_*}{}^2=0$ 
is satisfied, with \(\vec q_{1,*}\) supplying the longitudinal recoil and \(\vec q_{2,*}\) the two-loop transverse correction.

Lastly we can compute the scattering angle (which agrees with one derived from the incoming saddle):
\begin{align}
\Theta
=
-\frac{\bar{g}^2}
{2\pi m_2|\vec p_0|^2b_J}
+
\frac{\bar{g}^6}
{96\pi^3m_2^3|\vec p_0|^6b_J^3}
+\mathcal O(g^8).
\end{align}

\subsection{Scalar QED: probe limit}
We recall that the incoming eikonal in the static limit is
\begin{align}
\chi_{\rm in}
=
\frac{2E_1g}{|\vec p_1|}\log\frac{b_\perp}{b_{max}}
+
\frac{\pi g^2}{2|\vec p_1|b_\perp}
-
\frac{2E_1^2g^2}{|\vec p_1|^3}\frac{z}{b_\perp^2}
+\mathcal O(g^3),
\end{align}
where $E_1=\sqrt{\vec p_1^2+m_1^2}$.
The solution to the incoming saddle equations to one loop are 
\begin{align}
\vec b_{*}=\vec x_0+ 
\frac{2E_0g\,x_{0\parallel}}
{|\vec p_0|^2b_J^2}\,
\vec  b_J
+
\frac{2gm^2\log\frac{b_J}{b_{max}}}
{E_0|\vec p_0|^3}\,
\vec p_0+O(g^2),\\
\vec  q_*
=
\frac{2E_0g}{|\vec p_0|b_J^2}\vec b_J
-
\frac{\pi g^2}{2|\vec p_0|b_J^3}\vec b_J
-
\frac{2E_0^2g^2}{|\vec p_0|^4b_J^2}\vec p_0
+O(g^3).
\end{align}

Correspondingly, the scattering angle is given by
\begin{align}
\Theta%^{\rm sQED}
=
\frac{2E_0g}{p_0^2b_J}
-\frac{\pi g^2}{2p_0^2b_J^2}
+\mathcal O(g^3).
\end{align}

%%%%%%%%%%%%%%%%%%%%%%%%%%%%%%%%%%%%%%%%%
\section{Beyond the probe limit: 2-into-2 scattering in the center-of-mass frame}\label{sect:beyond-probe}
\subsection{Scalar-Yukawa: Averaged eikonal}
\label{avsy}

%%%%%%%%%%%%%%%%%%%%%%%%%%%%%%%%%%%%%%%%%
\subsubsection{The relativistic two-particle incoming wave packet}

We denote the incoming momenta by $p_1^\mu, p_2^\mu$ and outgoing momenta by $p'_1{}^\mu, p'_2{}^\mu$.
The average and momentum transfer on each worldline are
\begin{equation}
P_a^\mu\equiv\frac{p_a^\mu+p_a'{}^\mu}{2},
 \qquad
 q_a^\mu\equiv p_a'{}^\mu-p_a^\mu,
 \qquad a=1,2.
\end{equation}

The relativistic incoming state is built from two independent positive-energy on-shell one-particle wave packets.  We use
\begin{equation}
 d\Phi_a(p_a)
 \equiv
 \frac{d^4p_a}{(2\pi)^3}\,
\theta(p_a^0)\,\delta\left(p_a^2+m_a^2\right)
 =\frac{d^3p_a}{(2\pi)^3\,2E_a(\vec p_a)},
 \qquad
 E_a(\vec p_a)=\sqrt{m_a^2+|\vec p_a|^2}.
 \label{on-shell-measure}
\end{equation}
The two incoming mass-shell constraints are therefore part of the packet measure from the beginning.

We work in the COM frame and choose the incoming one-particle wave packets to be centered at opposite spatial momenta,
\begin{align}
 \varphi_1(\vec p_1)
 &=\mathcal N_1
   \exp\left[-\sigma|\vec p_1-\vec p_0|^2
    -i\vec p_1\cdot\vec x_{10}\right],
 \label{particle1envelope}\\
 \varphi_2(\vec p_2)
 &=\mathcal N_2
   \exp\left[-\sigma|\vec p_2+\vec p_0|^2
        -i\vec p_2\cdot\vec x_{20}\right].
 \label{particle2envelope}
\end{align}
The two-particle incoming state is
\begin{equation}
 |\Psi_{\rm in}\rangle
 =\int d\Phi_1(p_1)\,d\Phi_2(p_2)\,
   \varphi_1(\vec p_1)\varphi_2(\vec p_2)
   |p_1,p_2\rangle.
 \label{two-particle-packet}
\end{equation}
We emphasize that the  phrase ``COM frame'' refers to the center of the packet: the two Gaussians are centered at $\vec p_1=\vec p_0$ and $\vec p_2=-\vec p_0$, while the integration still spans the independent values of $\vec p_1$ and $\vec p_2$.  
For either one-particle wave packets in \eqref{particle1envelope} or \eqref{particle2envelope}, the momentum and coordinate standard deviations are
$
 \Delta p_a=\frac{1}{2\sqrt{\sigma}},$ and $
 \Delta x_a=\sqrt{\sigma}.$ 
For a semiclassical wave packet simultaneously localized in momentum and position space   we need to impose
\begin{equation}
 \frac{1}{p_0}\ll\sqrt{\sigma}\ll b_J.
\end{equation}

Defining the relative position of the two packet centers,
\begin{equation}
 \vec x_0\equiv\vec x_{10}-\vec x_{20},
 \qquad
 \vec p_0=(0,0,p_0),
 \qquad
 \vec x_0=(b_J,0, z_0),
\label{eq:packet-center}
\end{equation}
the orbital angular momentum at the packet center is given by
\begin{equation}
 \vec J=\vec x_0\times\vec p_0,
 \qquad
 J=|\vec J|=p_0 b_J.
 \label{eq:J-bJ}
\end{equation}
Here $b_J$ is fixed by the asymptotic two-particle packet.   The longitudinal parameter $z_0$ specifies where along the incoming orbit the packet is prepared; no physical scattering data will depend on it.

\subsubsection{Outgoing state and observable momentum}

The outgoing two-particle wave function is
\begin{equation}
 \Psi_{\rm out}(p_1',p_2')
 =\int d\Phi_1(p_1)\, d\Phi_2(p_2)\,
 \mathcal S(p_1',p_2';p_1,p_2)\,
 \varphi_1(\vec p_1)\varphi_2(\vec p_2),
\label{outgoing-two-particle-wavefunction}
\end{equation}
where $\mathcal S $ denotes corresponding the $S$-matrix element.
The expectation value of the outgoing momentum  of particle 1 is
\begin{equation}
 \langle\vec p_1{}'\rangle
 =\frac{\displaystyle
%\int\dd\Phi_1(p_1')\,\dd\Phi_2(p_2')\,
  \int d^4 p_1'\int d^4 p_2'\, \vec p_1{}'\,|\Psi_{\rm out}(p_1',p_2')|^2}
  {\displaystyle
   %\int\dd\Phi_1(p_1')\,\dd\Phi_2(p_2')\,
   \int d^4 p_1'\int d^4 p_2'\,|\Psi_{\rm out}(p_1',p_2')|^2}.
 \label{eq:particle1-expectation}
\end{equation}
Therefore the average momentum transferred to particle 1 is 
\begin{equation}
 \langle\vec q\rangle
 =\langle\vec p_1{}'\rangle-\vec p_0.
 \label{eq:mean-transfer-observable}
\end{equation}
The numerator and denominator of \eqref{eq:particle1-expectation} contain the same rapidly varying phase and will give rise to the same averaged saddle equations.

 Before the two massive worldlines are glued, the 
energy-momentum conservation on each worldline is implemented by its own
four-dimensional integral over the variables $b_1^\mu$ and $b_2^\mu$.  Let $\ell^\mu=\sum_i k_i^\mu $ denote the total
mediator momentum flowing from worldline 2 to worldline 1.  Suppressing the
internal mediator integrations and tensor structure, the relevant Fourier
factor is
\begin{equation}
 \int d^4b_1\,d^4b_2\,
 \exp\left\{-i b_1\cdot(q_1-\ell)
-i b_2\cdot(q_2+\ell)\right\}.
 \label{eq:two-b-fourier-factor}
\end{equation}
The sign of $\ell$ is conventional and indicates the direction of the chosen momentum-flow.

Next we change variables from $b_1$ and $b_2$ and introduce the average and difference variables
\begin{equation}
 b_{\rm av}^\mu\equiv\frac{b_1^\mu+b_2^\mu}{2},
 \qquad
 b^\mu\equiv b_1^\mu-b_2^\mu.
 \label{eq:bsum-b-definition}
\end{equation}
The exponent in \eqref{eq:two-b-fourier-factor} becomes
\begin{equation}
\exp( -i b_{\rm av}\cdot(q_1+q_2)
 -\frac{i}{2}b\cdot(q_1-q_2-2\ell)).
 \label{eq:bsum-b-fourier-exponent}
\end{equation}
The integration over $b_{\rm av}^\mu$ gives the overall energy-momentum  conservation law
\begin{equation}
\int d^4b_{\rm av}\,e^{-i b_{\rm av}\cdot(q_1+q_2)}
 =(2\pi)^4\delta^{(4)}(q_1+q_2)=(2\pi)^4\delta^{(4)}(p'_1-p_1+p'_2-p_2).
 \label{eq:bsum-overall-delta}
\end{equation}
Imposing this delta function,  we set
\begin{equation}
q_1^\mu=-q_2^\mu=q^\mu.
\end{equation} The remaining Fourier factor becomes
$e^{-i b\cdot(q-\ell)}$. Therefore, the remaining $b^\mu$ variable enters the vertex operators with the same factor $\exp(\frac i2 b\cdot k_i)$ on both worldlines if we choose to split the net factor democratically between the two worldlines.

Next we note that the transversality of the surviving Fourier coordinate is inherited from the translation invariance of the two
worldlines.  Integrating over the translation zero-modes yields  two Dirac delta functions: $\delta(\ell\cdot P_a)$. That means that the $b$ dependence in $\exp(i b\cdot \ell) \exp(-ib\cdot q)$ can be written as  $\exp(i b_\perp \cdot \ell) \exp(-i(b_\perp + b_\parallel ) \cdot q)$ with $b_\perp$ transverse to both $P_1$ and $P_2$ and $b_\parallel^\mu =b^\mu-b_\perp^\mu$.  Then,  integrating over $b_\parallel$ yields another set of two Dirac delta functions, $\delta(P_a \cdot q)$, which impose  the condition that the outgoing momenta are one the same mass-shell as the incoming ones: $p_a'^2=p_a^2$.
This leaves us with a two-dimensional $b_\perp^\mu$ auxiliary variable which is transverse to both worldline average momenta $P_a$.  
Hence, the averaged eikonal will depend on the magnitude of $b_\perp$ and $P_a^\mu$.

Next, define the half-sum $\vec p_s=(\vec p_1+\vec p_2)/2$  and half-difference  $\vec p_d=(\vec p_1-\vec p_2)/2$ for the incoming momenta. The Gaussian factors of the incoming wave packets become $\exp(-2\sigma \vec p_s^2-2\sigma (\vec p_d-\vec p_0)^2)$. The associated position-dependent phases $\exp(-i \vec p_1\cdot\vec x_{10}-i\vec p_2\cdot\vec x_{20})$ become $\exp(-i \vec p_s\cdot (\vec x_{10}+\vec x_{20}))\exp(-i \vec p_d\cdot x_0)$, where $\vec x_0$ is the relative distance between the two incoming packets. The COM saddle localizes $\vec p_s=0$. To avoid further complicating notation, on the COM saddle we set $\vec p_d=\vec p_1$. For the same reason we absorb the factor of 2 into $\sigma$.

For the COM saddle, let $E_a\equiv P_a^0>0$.   Then
\begin{equation}
 P_1^\mu=(E_1,\bP),
 \qquad
 P_2^\mu=(E_2,-\bP).
 \label{eq:P1P2-COM}
\end{equation}
For $q^\mu=(q^0,\bq)$, the two $\delta(P_a \cdot q)$ constraints give
\begin{equation}
 E_1q^0-\bP\cdot\bq=0,
 \qquad
 E_2q^0+\bP\cdot\bq=0,
\label{eq:q-COM-equations}
\end{equation}
and hence
\begin{equation}
 q^0=0,
 \qquad
 \bP\cdot\bq=0.
\label{qtrans}
\end{equation}
Similarly,
\begin{equation}
b_\perp=(0,\vec b_\perp)
\end{equation}
For the scattering kinematics, we choose unit vectors in the scattering plane according to
\begin{align}
 \hat P_*
=(\sin\alpha_*,0,\cos\alpha_*), \qquad
 \hat q_*=
(\cos\alpha_*,0,-\sin\alpha_*).
\end{align}
Then
\begin{equation}
 \vec P_*=P_*\hat P_*,
 \qquad
 \vec q_*=Q\hat q_*,
 \qquad
 \vec b_{\perp*}=b_{\perp*}\hat q_*. \label{kin1}
\end{equation}
Using
\begin{equation}
 \vec p_0=\vec P-\frac{\vec q}{2}
=(0,0,p_0)\end{equation}
gives
\begin{equation}
 P_*=p_0\cos\alpha_*,
 \qquad
 Q=2p_0\sin\alpha_*,
 \qquad
 \Theta=2\alpha_*,
 \label{kin2}
\end{equation}
where the magnitude of the momentum transferred is $Q$ and the scattering angle is $\Theta$.

%%%%%%%%%%%%%%%%%%%%%%%%%%%%%%%%%%%%%%%%%%%%%%%%%
\subsubsection{Averaged saddle equations }

We are now ready to tackle the derivation of the averaged saddle equations. We will work in more generality than the previous saddle analysis by allowing for the possibility of the eikonal phase to be complex.

Writing $b_\perp=|\vec b_\perp|$ and abbreviating the two-body eikonal
$\chi_{\rm av}(P_1,P_2,b_\perp^2)$ by $\chi_{\rm av}(P,b_\perp)$ on this configuration,
the $S$-matrix element is
\begin{equation}
 \mathcal S_{\rm COM}(\vec p_a\,',\vec p_a)
 =\mathcal N_{\rm av}
 \int_{\vec P^\perp}\dd^2\vec b_\perp 
 \int\frac{\dd\lambda}{2\pi}
 \exp\left\{
 i\left[
 \chi_{\rm av}(P,b_\perp)-\vec q\cdot\vec b_\perp
 +\lambda \vec P\cdot\vec q
 \right]
 \right\}.
 \label{eq:avg-amplitude}
\end{equation}
The Lagrange multipler $\lambda$ imposes the tranversality constraint \eqref{qtrans}.
The outgoing momentum expectation value contains a ket copy $(+)$ and a bra copy $(-)$ of the
incoming integration variables.  We define the average momentum and momentum transfer on worldline of particle 1, and the auxiliary transverse Fourier variables and Lagrange multipliers for each of the bra and ket outgoing states:
\begin{equation}
 \vec P^{(\pm)}=\frac{\vec p_1'+\vec p_1^{(\pm)}}{2},
 \qquad
 \vec q^{(\pm)}=\vec p_1'-\vec p_1^{(\pm)},
 \qquad
 \vec b_\perp^{(\pm)},
 \qquad
 \lambda^{(\pm)}.
 \label{eq:branch-Pq}
\end{equation}
Next we decompose  the averaged eikonal phase in terms of its real  and imaginary (absorptive/dissipative) parts:
\begin{equation}
 \chi_{\rm av}(P,b)=\chcons(P,b)+i\chabs(P,b),
 \qquad
 \chcons={\rm Re}\chi_{\rm av},
 \qquad
 \chabs={\rm Im}\chi_{\rm av}.
 \label{eq:chi-split-early}
\end{equation}
For each ket- and bra- states we abbreviate the real phases  by
\begin{equation}
 \Phi_R^{(\pm)}
 =\chcons(P^{(\pm)},b^{(\pm)}_\perp)
 -\vec q^{(\pm)}\cdot\vec b_\perp^{(\pm)}
 -\vec p_1^{(\pm)}\cdot\vec x_0
 +2\lambda^{(\pm)}\vec P^{(\pm)}\cdot\vec q^{(\pm)}.
 \label{eq:branch-actions}
\end{equation}
Up to smooth factors such as Lorentz measures,  the full exponent in the outgoing state probability factor is
\begin{align}
&
 \exp\left(
-\sigma \left(
 |\vec p_1^{(+)}-\vec p_0|^2
 +|\vec p_1^{(-)}-\vec p_0|^2
 \right)\right.
 \nonumber\\
 &\left.+i\Phi_R^{(+)}-i\Phi_R^{(-)}
 -\chabs(P^{(+)},b^{(+)}_\perp)
 -\chabs(P^{(-)},b^{(-)}_\perp)\right).
 \label{eq:doubled-exponent}
\end{align}
  The saddle equations for the two transverse Fourier coordinates $\vec b_\perp^{(\pm)}$ are
\begin{align}
 \vec q_*^{(+)}
 &=\left.
 \left(\grad_{\vec b_\perp}\chcons
       +i\grad_{\vec b_\perp}\chabs\right)
 \right|_{(+)},
 \label{q-plus}\\
 \vec q_*^{(-)}
 &=\left.
 \left(\grad_{\vec b_\perp}\chcons
       -i\grad_{\vec b_\perp}\chabs\right)
 \right|_{(-)}.
 \label{q-minus}
\end{align}
Integrating the two Lagrange multiplpiers $\lambda^\pm$ re-introduces the usual mass-shell condition for the outgoing states
\begin{equation}
 \vec P_*^{(\pm)}\cdot\vec q_*^{(\pm)}=0.
 \label{branch-shells}
\end{equation}

The two incoming-momentum saddle equations are
\begin{align}
 0={}&-2\sigma(\vec p_1^{(+)}-\vec p_0)
 +i \grad_{\vec p_1^{(+)}}\Phi_R^{(+)}
 -\grad_{\vec p_1^{(+)}}\chabs^{(+)},
 \label{branch-p-plus}\\
 0={}&-2\sigma(\vec p_1^{(-)}-\vec p_0)
 -i \grad_{\vec p_1^{(-)}}\Phi_R^{(-)}
 -\grad_{\vec p_1^{(-)}}\chabs^{(-)}.
 \label{branch-p-minus}
\end{align}
Here $\grad_{\vec p_1^{(\pm)}}$ denotes the derivative with respect to  $\vec p_1^{(\pm)} $,    at fixed $\vec p_1{}'$. Then, 
\begin{equation}
\left.
\grad_{\vec p_1^{(\pm)}}\chcons^{(\pm)}
\right|_{\vec p_1{}'}
=
\frac12\grad_{\vec P^{(\pm)}}\chcons^{(\pm)},
\end{equation}
and
\begin{equation}
\grad_{\vec p_1^{(\pm)}}\Phi_R^{(\pm)}
=
\vec b_\perp^{(\pm)}
+\frac12\grad_{\vec P^{(\pm)}}
\chcons^{(\pm)}(P^{(\pm)},b^{(\pm)}_\perp)
-\vec x_0
-2\lambda^{(\pm)}\vec p_0.
\label{dphir}
\end{equation}
The implicit derivative of \(\vec b_\perp^{(\pm)}\) cancels because of \eqref{q-plus} and \eqref{q-minus}. 

%%%%%%%%%%%%%%%%%%%%%%%%%%%%%%%%%%%%%%%%%%%%%%%
\subsubsection{Saddle equations assuming a real eikonal phase  }\label{sadreal}

For the sake of clarity we begin with a simplifying assumption, which we will relax in section \ref{dis}. Suppose that $\chabs=0$.  Then the two ket- and bra- saddle equations \eqref{branch-p-plus}, \eqref{branch-p-minus}  admit complex solutions, with equal real parts 
\begin{equation}
 {\rm Re} \,\vec p_{1*}^{(+)}={\rm Re }\,\vec p_{1*}^{(-)}=\vec p_0.
 \label{real-diagonal-saddle}
\end{equation}
The imaginary parts are given by
\begin{equation}
{\rm Im}\vec p_{1*}^{(\pm)}=\pm \frac{1}{2\sigma}\bigg( \vec b_{\perp*}^{(\pm)}
+\frac12\grad_{\vec P_0}
\chcons^{(\pm)}(P_0,b^{(\pm)}_{\perp*})
-\vec x_0
-2\lambda^{(\pm)}\vec p_0\bigg)\label{imagp1}
\end{equation}
where we used \eqref{dphir}.  We further expanded $\Phi_R^{(\pm)}$ around the real momentum, $\vec p_0$, and retained the leading order term, $\Phi_R^{(\pm)}(P_0,  b_{\perp*}^{(\pm)})$, with $P_0=\frac{|\vec p_1{}'+\vec p_0|}2.  $ This is justified since the imaginary parts of the incoming momentum saddle solution on the two copies are small in the narrow wave packet limit, $\sigma p_0^2\gg1$. 

This treatment is entirely equivalent with the previous relativistic saddle treatment in the probe limit.  There we introduced the sum and difference for the $(\pm)$ incoming momenta.  By completing squares and performing the expansion around COM wave packet center we were essentially solving the saddle equations \eqref{branch-p-plus}, \eqref{branch-p-minus}.

Indeed, after substituting the solution to the saddles evaluated thus far, including \eqref{q-plus} and \eqref{q-minus}, the outgoing state probability exponent is
\begin{align}
&\exp(-\frac 1{4\sigma} \bigg( \vec b_{\perp*}^{(+)}
+\frac12\grad_{\vec P_0}
\chcons^{(+)}(P_0,b^{(+))}_{\perp*})
-\vec x_0
-2\lambda^{(+)}\vec p_0\bigg)^2)\nonumber\\
&\times\exp(-\frac 1{4\sigma}  \bigg( \vec b_{\perp*}^{(-)}
+\frac12\grad_{\vec P_0}
\chcons^{(-)}(P_0,b^{(-))}_{\perp*})
-\vec x_0
-2\lambda^{(-)}\vec p_0\bigg)^2).
\end{align}

Next integrate out the Lagrange multipliers. This eliminates the longitudinal component of $ \vec b_{\perp*}^{(\pm)}
+\frac12\grad_{\vec P_0^{(\pm)}}
\chcons^{(\pm)}(P_0^{(\pm)},b^{(\pm)}_{\perp*})
-\vec x_0$ in the probability exponent, and we are left with the transverse projection onto $\vec p_0$. Not only this, but we also notice that the two copies exponentials have identical expressions.  All together,  the outgoing state probability exponential has been reduced to
\begin{equation}
\exp(-\frac 1{2\sigma} \bigg[\bigg(1-\frac{\vec p_0}{|\vec p_0|^2} \vec p_0\cdot\bigg)( \vec b_{\perp*}
+\frac12\grad_{\vec P_0}
\chcons
(P_0,b_{\perp*})
-\vec x_0)
\bigg]^2)
\end{equation}

Now, perform the integral over the outgoing momentum.  It will be localized on the solution to
\begin{equation}
\bigg(1-\frac{\vec p_0}{|\vec p_0|^2} \vec p_0\cdot\bigg)( \vec b_{\perp*}
+\frac12\grad_{\vec P_*}
\chcons
(P_*,b_{\perp*})
-\vec x_0)=0\label{sadb}
\end{equation}

Using the scattering kinematics given in \eqref{kin1} and \eqref{kin2}, 
\eqref{sadb} evaluates to
\begin{equation}
 b_J\left.
 =b_{\perp*}\cos\alpha_*
+\frac12\partial_P\chcons(P_,b_{\perp})\right|_{P=P_*,\,b=b_{\perp*}}\sin\alpha_*,\label{mainavsad1}
\end{equation}
while the remaining $b_\perp$ saddle (from \eqref{q-plus} or \eqref{q-minus}) gives:
\begin{equation}
Q= 2p_0\sin\alpha_*
=-\left.\partial_b\chcons(P,b_\perp)\right|_{P=P_*,\,b_\perp=b_{\perp*}}.\label{mainavsad2}
\end{equation}
The averaged saddle equations have been reduced to \eqref{mainavsad1} and \eqref{mainavsad2}. These are two coupled equations for the two unknowns $b_*$ and
$\alpha_*$.  The physical scattering angle is $\Theta=2\alpha_*$ and the magnitude of the momentum transferred is $Q$.

We proceed to solve them perturbatively.

\subsubsection{Scalar Yukawa averaged eikonal}

The tree averaged eikonal evaluated using dim reg is given by
\begin{align}
 \chi_{0,\rm av}(P,b_\perp)
&=\frac{\gb^2\,\pi^{-1+\epsilon}b_\perp^{2\epsilon}\Gamma(-\epsilon)}
 {4\sqrt{s}\,P}
 \nonumber\\
 &=-\frac{\gb^2}{4\pi\sqrt{s}\,P}
 \left[
 \frac1\epsilon+\gamma_E+\log(\pi b_\perp^2)
 \right]+\Order(\epsilon)
 \label{eq:tree-expanded}
\end{align}
where we retained the IR pole and finite part.
The one-loop averaged eikonal vanishes to leading order (it is evanescent)
\begin{equation}
 \chi_{1,\rm av}=\Order(\epsilon\gb^4),
\end{equation}
and does not contribute to the momentum transferred through \(\Order(\gb^6)\).

The two-loop potential-region term is
\begin{equation}
 \chi_{2,\rm pot}(P,b_\perp)
 =\frac{\gb^6}{128\pi^3s^{3/2}P^5b_\perp^2}
 \left[
 \frac1\epsilon+3\gamma_E+3\log(\pi b_\perp^2)
 \right]+\Order(\epsilon).
 \label{eq:potential}
\end{equation}
The real part of the averaged eikonal (the full soft region) phase is often written as a potential-region term plus a remainder called radiation reaction:
\begin{align}
 \Re\chi_{2,\rm av}(P,b_\perp)-\chi_{2,\rm pot}(P,b_\perp)
 =
 \frac{\gb^6}{32\pi^3b_\perp^2M_1^4M_2^4\bar\rho^2}
 \Bigg[
 \frac{M_1^4+M_2^4}{6M_1^2M_2^2}
 +\frac{\bar\rho+\bar\gamma\log x}{\bar\rho^3}
 \Bigg],
 \label{real-soft-difference}
\end{align}
where $\bar \rho$ is  defined in terms of $\bar\gamma$ as
\begin{equation}
\bar \rho=\sqrt{\bar\gamma^2-1}.
\end{equation}
When working to order \(\gb^6\), the quantities in \eqref{real-soft-difference} may be evaluated at
\begin{equation}
 M_a=m_a,
 \qquad
 \bar\gamma=\gamma,
 \qquad
 \bar\rho=\rho,
 \qquad
 x=\gamma-\rho.
\end{equation}

The complete imaginary two-loop eikonal  phase is
\begin{align}
 &\Im\chi_{2,\rm av}(P,b_\perp)
 ={}-
 \frac{\Re\chi_{2,\rm soft}(P,b_\perp)-\chi_{2,\rm pot}(P,b_\perp)}{\pi}
 \left[
 \frac1\epsilon+3\gamma_E+3\log(\pi b_\perp^2)-2\log(2\bar\rho)
 \right]
 \nonumber\\
 &-
 \frac{\gb^6}{32\pi^4b^2M_1^4M_2^4\bar\rho^2}
 \Bigg[
 \frac{M_1^4+M_2^4}{6M_1^2M_2^2}
 \left(\frac83-4\bar\rho^2\right)
 +\frac{2\bar\rho-\bar\gamma\left[\log^2x+\operatorname{Li}_2(1-x^2)\right]}
 {\bar\rho^3}
 \Bigg]+\Order(\epsilon).
 \label{eq:imaginary-full}
\end{align}
Its  residue obeys
\begin{equation}
 \Delta\chi_{2,\rm RR}\equiv\Re\chi_{2,\rm av}-\chi_{2,\rm pot}
 =-\pi\operatorname*{Res}_{\epsilon=0}\Im\chi_{2,\rm av},
 \label{eq:infrared-relation}
\end{equation}
where the left hand side is the radiation reaction. 

\subsubsection{Perturbative solution to the  saddle assuming a real eikonal phase}

 We solve perturbatively and write
\begin{align}
\alpha_*&=\alpha_{0,*}+\alpha_{2,*}+\Order(\gb^8),
 \label{eq:alpha-expansion}\\
Q_*&=Q_{0,*}+Q_{2,*}+\Order(\gb^8),
 \label{eq:Q-expansion}\\
 b_{\perp*}&=b_J+\delta b_{1,*}+\Order(\gb^6),
 \label{eq:b-expansion}\\
 P_*&=p_0+\delta P_{1,*}+\Order(\gb^6).
 \label{eq:P-expansion}
\end{align}
Here $\alpha_{0,*}$ and $Q_{0,*}$ are of order $\gb^2$, while
$\delta b_{1,*}$ and $\delta P_{1,*}$ are of order $\gb^4$.  The
subscript ``$1$" on these shifts indicates the order at which they first enter the
iteration. Lastly $\alpha_{2,*}$ and $Q_{2,*}$ are of order $\gb^6$.

We begin with the tree-level averaged eikonal and evaluate
\begin{align}
 Q_{\rm tree}(P,b_\perp)
 &\equiv-\partial_{b_\perp}\chi_{0,\rm av}(P,b_\perp)
 =-\frac{2\epsilon}{b_{\perp}}\chi_{0,\rm av}(P,b_\perp)
 \nonumber\\
 &=\frac{\gb^2}{2\pi\sqrt{s}\,P b_\perp}
 \left\{1+\epsilon\left[\gamma_E+\log(\pi b_\perp^2)\right]
 +\Order(\epsilon^2)\right\}.
 \label{treeQ-regulated}
\end{align}
We will make further use of the following derivative identities:
\begin{equation}
 \partial_{b_\perp} Q_{\rm tree}
 =\frac{2\epsilon-1}{b_\perp}Q_{\rm tree},
 \qquad
 \partial_P Q_{\rm tree}
 =-\frac1P Q_{\rm tree},
 \label{eq:treeQ-derivatives}
\end{equation}
and
\begin{equation}
 \partial_P\chi_{0,\rm av}
 =-\frac1P\chi_{0,\rm av}
 =\frac{b_\perp}{2\epsilon P}Q_{\rm tree}.
 \label{eq:treeP-derivative}
\end{equation}
Keeping the exact factors of $\epsilon$ in these relations is essential: the
finite two-loop result contains products of an $\mathcal O(\epsilon)$ tree factor
with the $1/\epsilon$ displacement of $b_{_\perp*}$.

At order leading order $\gb^2$, the saddle Eq.~\eqref{treeQ-regulated} may be evaluated at
$P=p_0$ and $b=b_J$:
\begin{align}
 Q_{0,*}
 &=Q_{\rm tree}(p_0,b_J)
 \nonumber\\
 &=\frac{\gb^2}{2\pi\sqrt{s}\,p_0b_J}
 \left\{1+\epsilon\left[\gamma_E+\log(\pi b_J^2)\right]
 +\Order(\epsilon^2)\right\}.
 \label{eq:tree-Q-regulated}
\end{align}
Since $Q_{0,*}=2p_0\alpha_{0,*}+\Order(\gb^6)$,
\begin{equation}
 \alpha_{0,*}
 =\frac{\gb^2}{4\pi\sqrt{s}\,p_0^2b_J}
 \left\{1+\epsilon\left[\gamma_E+\log(\pi b_J^2)\right]
 +\Order(\epsilon^2)\right\}.
 \label{eq:tree-alpha-regulated}
\end{equation}
Taking $\epsilon\to0$ gives the leading order momentum transferred and scattering angle $\Theta$
\begin{equation}
 Q_*=\frac{\gb^2}{2\pi\sqrt{s}\,p_0b_J}+\mathcal O(\gb^4),
 \qquad
\Theta=2\frac{\gb^2}{4\pi\sqrt{s}\,p_0^2b_J}+\mathcal O(\gb^4).
 \label{eq:tree-solution}
\end{equation}

Although the finite one-loop averaged phase vanishes, the nonlinear
saddle equations yield order-$\gb^4$ shifts of $b_{\perp*}$ and $P_*$. Expanding \eqref{mainavsad1} through this order gives
\begin{align}
 b_J
 ={}&(b_J+\delta b_{1,*})
 \left(1-\frac{\alpha_{0,*}^2}{2}\right)
 -\frac{\alpha_{0,*}}{2}
\partial_P\chi_{0,\rm av}\bigg|_{P=p_0,b_\perp=b_J}
 +\Order(\gb^6).
 \label{eq:b-equation-expanded}
\end{align}
Therefore
\begin{equation}
 \delta b_{1,*}
 =\frac{b_J\alpha_{0,*}^2}{2}
 +\frac{\alpha_{0,*}}{2}
 \partial_P\chi_{0,\rm av}\bigg|_{P=p_0,b_\perp=b_J}.
 \label{eq:b-shift-intermediate}
\end{equation}
Using $\alpha_{0,*}=Q_{0,*}/(2p_0)$ and
\eqref{eq:treeP-derivative}, this can be written as:
\begin{equation}
 \delta b_{1,*}
 =\frac{b_J\,Q_{0,*}^2}{8p_0^2}
 \left(1+\frac1\epsilon\right).
 \label{eq:b-shift-exact-epsilon}
\end{equation}
Substituting \eqref{eq:tree-Q-regulated} and expanding only now yields
\begin{equation}
 \delta b_{1,*}
 =
 \frac{\gb^4}{32\pi^2s\,p_0^4b_J}
 \left[
 \frac1\epsilon+1+2\gamma_E+2\log(\pi b_J^2)
 \right]
 +\Order(\epsilon\gb^4).
 \label{eq:b-shift}
\end{equation}
Thus
\begin{equation}
 b_*=b_J+\delta b_{1,*}+\Order(\gb^6).
\end{equation}

The shift of the averaged momentum follows directly from exact COM kinematics:
\begin{align}
 P_*
 &=p_0\cos\alpha_*
 =p_0-\frac{p_0\alpha_{0,*}^2}{2}+\Order(\gb^6),
 \nonumber\\
 \delta P_{1,*}
 &=-\frac{Q_{0,*}^2}{8p_0}
 =-\frac{\gb^4}{32\pi^2s\,p_0^3b_J^2}
 +\Order(\epsilon\gb^4).
 \label{eq:P-shift}
\end{align}
There is no finite order-$\gb^4$ correction to the transfer magnitude: the
one-loop phase vanishes as $\epsilon\to0$, while inserting the shifts
\eqref{eq:b-shift} and \eqref{eq:P-shift} into the $Q_{\rm tree}$ first contributes at order
$\gb^6$.

We are now moving on to two-loop order. Expanding the saddle Eq.~\eqref{mainavsad2} in the coupling constant $\gb$ and keeping consistently terms of order $\gb^6$ we obtain
\begin{align}
 Q_{2,*}={}&
 \delta b_{1,*}
 \left.\partial_bQ_{\rm tree}\right|_{p_0,b_J}
 +\delta P_{1,*}
 \left.\partial_PQ_{\rm tree}\right|_{p_0,b_J}
 \nonumber\\
 &
 +\left(Q_{2,*}^{\rm two-loop}-Q_{2,*}^{\rm pot}\right)+Q_{2,*}^{\rm pot}.
 \label{eq:Q2-decomposition}
\end{align}
where $Q_{\rm tree}$ was defined earlier in \eqref{treeQ-regulated}. 
The first line is the tree momentum transferred evaluated on the shifted the saddle solution to order $\gb^6$.
The second line
 introduced the terms obtained from the two-loop eikonal evaluated on the zeroth order solution:
 \begin{equation}Q_{2,*}^{\rm two-loop}=-\partial_{b_\perp}\chi_{2,\rm av}\bigg|_{({b_\perp=b_J, P=p_0})},\qquad 
    Q_{2,*}^{\rm pot}=-\partial_{b_\perp}\chi_{2,\rm pot}\bigg|_{({b_\perp=b_J, P=p_0})}.
\end{equation}

Using \eqref{eq:treeQ-derivatives},\eqref{eq:b-shift-exact-epsilon} and \eqref{eq:P-shift}, we find:
\begin{align}
 \delta Q_{2,*}^{\rm  tree}
 &\equiv
 \delta b_{1,*}
 \left.\partial_bQ_{\rm tree}\right|_{p_0,b_J}
 +\delta P_{1,*}
 \left.\partial_PQ_{\rm tree}\right|_{p_0,b_J}
 \nonumber\\
 &=\frac{Q_{0,*}^3}{8p_0^2}
 \left(2\epsilon+2-\frac1\epsilon\right).
 \label{eq:shifted-tree-exact-epsilon}
\end{align}
Now substitute \eqref{eq:tree-Q-regulated}.  The factor proportional to
$\epsilon[\gamma_E+\log(\pi b_J^2)]$ in $Q_{0,*}^3$ multiplies the pole in
\eqref{eq:shifted-tree-exact-epsilon} and must be retained.  The result is
\begin{equation}
 \delta Q_{2,*}^{\rm  tree}
 =\frac{\gb^6}{64\pi^3s^{3/2}p_0^5b_J^3}
 \left[
 -\frac1\epsilon+2-3\gamma_E-3\log(\pi b_J^2)
 \right].
 \label{eq:shifted-tree}
\end{equation}

The  potential-region term is obtained by differentiating
\eqref{eq:potential}:
\begin{align}
 Q_{2,*}^{\rm pot}
 &=-\partial_{b_\perp}\chi_{2,\rm pot}(P,b_\perp)\bigg|_{({b_\perp=b_J, P=p_0})}
 \nonumber\\
 &=\frac{\gb^6}{64\pi^3s^{3/2}p_0^5b_J^3}
 \left[
\frac1\epsilon-3+3\gamma_E+3\log(\pi b_J^2)
 \right].
 \label{eq:direct-potential}
\end{align}
Adding \eqref{eq:shifted-tree} and \eqref{eq:direct-potential}, yields
\begin{equation}
 \delta Q_{2,*}^{\rm tree}+Q_{2,*}^{\rm pot}
 =-\frac{\gb^6}{64\pi^3s^{3/2}p_0^5b_J^3}.
 \label{eq:potential-sum}
\end{equation}
The $1/\epsilon$ pole, the scale $\mu$ logarithm, and the Euler constant have canceled
explicitly.  This cancellation would have been missed if the leading order identification of $b_{\perp*}$ with 
 $b_J$ had been maintained.  

At order $\gb^6$, second term on the right hand side of 
\eqref{real-soft-difference} can be evaluated at their leading saddle  values:
\begin{align}
 Q_{2,*}^{\rm two-loop}-Q_{2,*}^{\rm pot}
 ={}&-\partial_{b_\perp}
 \left(\Re\chi_{2,\rm av}-\chi_{2,\rm pot}\right)
 \bigg|_{({b_\perp=b_J, P=p_0})}
 \nonumber\\
 ={}&
 \frac{\gb^6}{16\pi^3b_J^3m_1^4m_2^4\rho^2}
 \left[
 \frac{m_1^4+m_2^4}{6m_1^2m_2^2}
 +\frac{\rho+\gamma\log x}{\rho^3}
 \right].
 \label{eq:finite-soft-kick}
\end{align}
Combining the tree result, \eqref{eq:potential-sum}, and
\eqref{eq:finite-soft-kick} gives the momentum transferred through two loops:
\begin{align}
 Q_*
 ={}&\frac{\gb^2}{2\pi\sqrt{s}\,p_0b_J}
 -\frac{\gb^6}{64\pi^3s^{3/2}p_0^5b_J^3}
 \nonumber\\
 &+\frac{\gb^6}{16\pi^3b_J^3m_1^4m_2^4\rho^2}
 \left[
 \frac{m_1^4+m_2^4}{6m_1^2m_2^2}
 +\frac{\rho+\gamma\log x}{\rho^3}
 \right]
 +\Order(\gb^8).
 \label{eq:Q-final}
\end{align}

Finally,
\begin{equation}
 \Theta=2\arcsin\left(\frac{Q_*}{2p_0}\right)
 =\frac{Q_*}{p_0}+\frac{Q_{0,*}^3}{24p_0^3}+\Order(\gb^8).
 \label{eq:theta-expansion}
\end{equation}
The cubic term in \eqref{eq:theta-expansion} must be included because
$Q_{0,*}^3=\Order(\gb^6)$.  Substitution gives
\begin{align}
 \Theta
 ={}&\frac{\gb^2}{2\pi\sqrt{s}\,p_0^2b_J}
 -\frac{\gb^6}{96\pi^3s^{3/2}p_0^6b_J^3}
 \nonumber\\
 &+\frac{\gb^6}{16\pi^3p_0b_J^3m_1^4m_2^4\rho^2}
 \left[
 \frac{m_1^4+m_2^4}{6m_1^2m_2^2}
 +\frac{\rho+\gamma\log x}{\rho^3}
 \right]
 +\Order(\gb^8).
 \label{eq:theta-final}
\end{align}

We must caution that this is not yet the final expression for either the momentum transferred or scattering angle, since we have not accounted for the full two-loop eikonal phase. In the next section we will tackle the missing piece.

\subsubsection{Dissipative saddle equations and inclusive processes}\label{dis}

With a nonzero imaginary part of the averaged eikonal phase, the incoming momenta on the two bra- and ket branches are no longer localized at the center of the incoming wave packet. In particular, the stationary equations for the common outgoing momenta yield, through two-loop order,
\begin{equation}
\frac{\vec p_{1*}^{(+)}+\vec p_{1*}^{(-)}}{2}
=\vec p_0-
\left.
\frac{
\grad_{P_1^{(+)}}\chabs^{(+)}
+\grad_{P_1^{(-)}}\chabs^{(-)}
}{4\sigma}
\right.
+\mathcal O(g^8).
\end{equation}

This displacement has a simple interpretation. Restricting the outgoing states to the elastic two-particle sector introduces an additional suppression factor in the wave-packet integrand,
\begin{equation}
\exp\left[
-\sigma(\vec p_1^{(+)}-\vec p_0)^2
-\sigma(\vec p_1^{(-)}-\vec p_0)^2
-\chabs^{(+)}-\chabs^{(-)}
\right].
\end{equation}

Since the imaginary eikonal first appears at two loops, its contribution to the stationary equations can be evaluated on the lower-order real saddle, which is diagonal. Consequently,
\begin{equation}
\frac{\vec p_{1*}^{(+)}+\vec p_{1*}^{(-)}}2
=\vec p_0-
\left.\frac{1}{2\sigma}
\grad_{P_1}\chabs
\right|_{\rm real\,saddle*}
+\mathcal O(\gb^8).
\end{equation}
Note that the saddle solution ceases to remain diagonal at order $\mathcal O(\gb^6)$ since
\begin{equation}
\vec p_{1,*}^{(+)}-\vec p_{1,*}^{(-)}
=-2i\grad_{b_\perp}\chabs
\bigg|_{\rm real\,saddle*}+\mathcal O(\gb^8).
\end{equation}

The imaginary phase reweights the incoming momentum distribution according to the probability of remaining in the exclusive elastic channel. The infrared pole in the two-loop averaged eikonal, \eqref{eq:imaginary-full}, renders this displacement infrared divergent.

More fundamentally, the probability of the strictly elastic scattering contains the suppression factor
\begin{equation}
\exp(-2\chabs)\longrightarrow 0
\qquad \text{as}\qquad \epsilon\to0^-.
\end{equation}

We are therefore led to include outgoing states containing unresolved soft scalar radiation, following Weinberg's prescription~\cite{Weinberg:1965nx}. Their contribution will cancel the exclusive IR imaginary eikonal pole and lead to an IR safe observable. To the perturbative order we are working on, $\mathcal O(\gb^6)$, there is only one set of radiation states which we need to include, those with a single soft unresolved mediator Yukawa scalar besides the two classical scattering scalars. Including these states in the density matrix and tracing over the unresolved radiation introduces contractions between the ket and bra worldlines through an on-shell scalar propagator. The corresponding connected worldline diagrams contain six worldline vertices, two virtual scalar propagators, one on-shell soft scalar propagator and two worldline contractions. Their $\hbar$  scaling is classical, as can be seen by this power counting:
\begin{equation}
\hbar^{-6}\,\hbar^2\,\hbar\,\hbar^2
=\hbar^{-1}.
\end{equation}
The same worldline factorization argument that establishes exponentiation of the elastic eikonal applies to these diagrams. 
For example, the scattering amplitude for $2\to2+n$ where $n$ denotes the number of soft radiated (from the worldline of the hard scattering particles) scalars factorizes as 
\begin{equation}
    \mathcal A=e^{i\chi(b)}
    \mathcal A_{\rm min\,connected}(2\to2+n;b;k_{\{n\}}).
\end{equation}
Building the density matrix involves two such copies where we sum over zero radiation terms, and trace over any number $n$ of soft mediators.

Consequently, the inclusive eikonal through two loops is given by
\begin{equation}
i\chi_{\rm incl}
={}i\chcons^{(+)}-i\chcons^{(-)}
-\chabs^{(+)}-\chabs^{(-)}
+\int d\Phi(k)\,
\mathcal A^{(+)}(k)\mathcal A^{(-)\star}(k)
+O(\gb^8),
\label{inclusive-eikonal}
\end{equation}
where the first four terms are the exclusive scattering contribution, where $\mathcal A^{(\pm)}(k)$ denote the connected single-emission worldline amplitudes of order $\gb^3$, and where
the integration measure over the soft on-shell mediator is \begin{equation}
d\Phi(k)=
\frac{d^{D-1}\vec k}{(2\pi)^{D-1}2\omega},
\qquad \omega=|\vec k|.
\end{equation}
Crucially, all terms retain a dependence on the auxiliary Fourier variables $b^{(\pm)}$ which are responsible for imposing momentum conservation, including now radiation.

The last term in \eqref{inclusive-eikonal} corresponds to the three-particle cuts of the two-loop elastic diagrams. The star denotes complex conjugation. Writing
\begin{equation}
\mathcal A(k)=\mathcal A_{\rm wl1}(k)+\mathcal A_{\rm wl2}(k),
\end{equation}
where the subscript on $\mathcal A$ identifies the emitting worldline, we recognize three distinct contributions, corresponding to emission from either worldline and their interference. As we show below, these reproduce precisely the three terms in the coefficient of the infrared pole of the imaginary two-loop eikonal, and match the three terms in the radiation reaction residue \eqref{eq:infrared-relation} given in \eqref{real-soft-difference}.

There are two classes of diagrams: $\mathcal A_{{\rm wl\,}a}^{(+)}(k) (\mathcal A_{
{\rm wl\,}a}^{(-)}(k))^\star$ and $\mathcal A_{{\rm wl\,}1}^{(+)} (k)(\mathcal A_{{\rm wl\,}2}^{(-)}(k))^\star$ (plus its complex conjugate). We have
\begin{align}
\mathcal A_{{\rm wl\,}1}(k)
={}&\gb^3e^{-ik\cdot b_1}
\int\frac{d^4\ell}{(2\pi)^4}
e^{i\ell\cdot(b_1-b_2)}
\delta\big(P_1\cdot(\ell-k)\big)
\delta(P_2\cdot\ell)
\frac{\ell\cdot k}
{(\ell^2-i0)(P_1\cdot k)^2}.
\end{align}

Note that the IR pole of this amplitude (obtained from an integral of the type $\int d\omega\,\omega^{1-2\epsilon}$, with $\omega$ the energy of the on-shell soft scalar) comes from the  measure $d\Phi(k)\sim\omega^{2-2\epsilon}$ and $(k^\mu/(P_1\cdot k)^2)^2\sim 1/\omega^2$ factors. This means that to extract the contribution to the IR pole only, we can set $k=0$ elsewhere in the integrand. The remaining integral can be expressed in terms of the tree level eikonal
\begin{equation}
    \mathcal A_{{\rm wl\,}1}(k)\bigg|_{\rm IR\,pole}=-i\frac{\gb}{(P_1\cdot k)^2}k^\mu\frac{\partial}
    {\partial {b_\perp}^\mu}\,
    \chi_{0,\rm av}.
\end{equation}
Substituting \eqref{eq:tree-expanded} yields
\begin{equation}
\mathcal A_{{\rm wl\,}1}(k)\bigg|_{\rm IR\,pole}
=
\frac{i\gb^3}{2\pi M_1M_2\bar\rho}
\frac{b_\perp\cdot k}
{b_\perp^2(P_1\cdot k)^2},
\end{equation}
where at this point $b_\perp$ is the relative Fourier variable, as in Section \ref{sadreal}. We further  evaluate
\begin{equation}
    \bigg[\int d\Phi(k)\bigg(|\mathcal A_{{\rm wl\,}1}(k)|^2+|\mathcal A_{{\rm wl\,}2}(k)|^2\bigg)\bigg]\bigg|_{\rm IR\,pole}=-\frac{\gb^6}{16\pi^4 b_\perp^2M_1^4M_2^4\bar\rho^2}
 \Bigg[
 \frac{M_1^4+M_2^4}{6M_1^2M_2^2}\Bigg]\frac{1}{\epsilon}.
\end{equation}
All together this contribution to \eqref{inclusive-eikonal}
cancels the corresponding IR divergence 
part of \eqref{eq:imaginary-full}.
The remaining IR divergent terms cancel similarly against the mixed diagrams with the soft on-shell scalar emitted from one worldline and absorbed 
on the other. 

The main conclusion is that the inclusive scattering processes must be considered once the exclusive eikonal phase develops an imaginary pole. The soft unresolved radiation will cancel the pole, as noted by Weinberg~\cite{Weinberg:1965nx}. The saddle analysis can be carried out using the IR safe inclusive eikonal, given in Eq.~\eqref{inclusive-eikonal}.

\section{Conclusion}\label{sect:conclusions}

To summarize, we revisited the exponentiation of the eikonal in WQFT and elucidated how classical information is encoded in the eikonal phase while keeping two different momenta fixed: the incoming momentum and the average of the in- and out-momentum. In the usual formulation of WQFT \cite{Mogull:2020sak}, the eikonal phase is a function of the average momentum and an auxiliary variable $b^\mu$, which implements momentum conservation on each worldline. The scattering amplitude itself can be written in an exponentiated form inside the Fourier integral of the variable $b^\mu$ \cite{Du:2024rkf}. However, for fixed incoming momentum, the average momentum is dependent on $q^\mu$, the Fourier conjugate of $b^\mu$. The exponentiation of the Fourier transform of the scattering amplitude is not following immediately from this. We showed that by re-packaging the $q^\mu$ dependence of the WQFT vertices into the worldline propagator can organize the amplitude in terms of a new eikonal phase -- the incoming eikonal -- which shows that the Fourier transform of the amplitude exponentiates with fixed incoming momentum. The new worldline contractions which achieve this re-packaging turn out to be a Dirichlet-Newmann Green's function on the half-line \cite{Bastianelli:2025xne}. 

These different organizations of the eikonal, namely the incoming and averaged organizations, tell us that the eikonal phase itself is not a physical observable. The structure of the eikonal, including apparent IR divergences, depends on the choice of parameterization. As illustrated with the scalar Yukawa example, the averaged eikonal at two-loop has a non-trivial $b^\mu$-dependent divergence, while the incoming eikonal is finite. The divergence is puzzling if we na\"ively identify the auxiliary variable $b^\mu$ as the impact parameter. Instead, the relation of $b^\mu$ to the physical impact parameter conjugate to the fixed momentum only emerges when we compute observables by systematically solving the saddle equation.

Using both eikonals, we computed the scattering angle and transferred momentum in the saddle point approximation (the ``Goldilocks zone" \cite{Kosower:2018adc}) for non-relativistic scattering, scalar Yukava and scalar QED. The different parameterizations give the same classical observables as expected. In particular, the real divergence in the two loop averaged eikonal phase  gets canceled by a divergence in the relationship between the unphysical saddle solution $b_\star$ and the physical impact parameter $b_J$. The divergence in the imaginary part of the averaged eikonal  is canceled by accounting for  inclusive scattering proceess with  real soft radiation \cite{Weinberg:1965nx}.

In short, the eikonal phase and the associated saddle equations together contain the classical scattering information. Different parameterizations change both the eikonal and the saddle equations, with the physical observables intact. Issues such as the two-loop divergence present in WQFT calculations in the average momentum case are thus resolved when appropriately accounting for saddle quantities relative to eikonal quantities, while the incoming eikonal is finite at one and two loops.

\textbf{Acknowledgments}
{YD would like to acknowledge support from  China Postdoctoral Science Foundation No.2025M773334.}
%%%%%%%%%%%%%%%%%%%%%%%%%%%%%%%%%%%%%%%%%%%%
\begin{appendix}
    \section{Conventions}\label{sect:conventions}
    
In the relativistic theories, we use the mostly-plus metric and dim reg
\begin{equation}
 \eta_{\mu\nu}=\operatorname{diag}(-,+,+,+),
 \qquad D=4-2\epsilon.
\end{equation}
We set the dimensional regularization scale $\mu$ and $\hbar$ equal to one unless explicitly restored.\footnote{The WQFT classical scaling is imposed before setting \(\hbar=1\): hard particle momenta are $\Order(\hbar^0)$, the physical transfer is soft $(q=\Order(\hbar))$, and the classical irreducible eikonal is $\Order(\hbar^{-1})$.  }
For particle \(a=1,2\) we defined
\begin{equation}
 P_a^\mu=\frac{p_a^\mu+p_a^\mu{}'}2,
 \qquad
 M_a=\sqrt{-P_a^2},
 \qquad
 M_a^2=m_a^2+\frac{q^2}{4},
 \qquad
 q^\mu=p_1^\mu{}'-p_1^\mu.
 \label{eq:definitions}
\end{equation}
Furthermore,
\begin{equation}
    \gamma=-\frac{p_1\cdot p_2}{m_1 m_2}, \qquad \rho=\sqrt{\gamma^2-1}.
\end{equation}
The invariant averaged boost and its associated rapidity variable are
\begin{equation}
 \bar\gamma=-\frac{P_1\cdot P_2}{M_1M_2}
 =\frac{1+x^2}{2x},
 \qquad
 \bar\rho=\sqrt{\bar\gamma^2-1}=\frac{1-x^2}{2x},
 \qquad 0<x<1.
 \label{eq:gamma-rho-x}
\end{equation}

Writing
\begin{equation}
 E_a=\sqrt{m_a^2+\vec p^2},
 \qquad
 s=(E_1+E_2)^2,
\end{equation}
one finds the COM identities
\begin{equation}
 M_1M_2\bar\rho=P\sqrt{s},
 \label{eq:rho-identity}
\end{equation}
\begin{equation}
 M_1^2+M_2^2+2\bar\gamma M_1M_2=s,
 \label{eq:s-identity}
\end{equation}
where $P=|\vec P|$.
Indeed, in the COM frame
\begin{equation}
 P_1=(E_1,\vec P),
 \qquad
 P_2=(E_2,-\vec P),
\end{equation}
so that
\begin{equation}
 (M_1M_2\bar\rho)^2
 =(-P_1\cdot P_2)^2-M_1^2M_2^2
 =P^2(E_1+E_2)^2.
\end{equation}

\end{appendix}

\bibliography{main}
\bibliographystyle{JHEP}

\end{document}